\documentclass[aps,prl,reprint,nofootinbib,nobibnotes,longbibliography]{revtex4-2}
\usepackage[T1]{fontenc}
\usepackage{lmodern}
\usepackage{amsmath,amssymb,bm,graphicx,booktabs,microtype}
\usepackage{xcolor}
\usepackage[colorlinks=true,citecolor=magenta,linkcolor=blue,urlcolor=blue]{hyperref}
\graphicspath{{figures/}}
\newcommand{\De}{\mathcal D}
\newcommand{\Nm}{\mathcal N_m}
\newcommand{\Tr}{\operatorname{Tr}}

\begin{document}
\title{Photodetection Interference Engineers Mechanical Wigner Negativity}
\author{Jiahua Li}\email{huajia\_li@126.com}
\affiliation{School of Physics, Huazhong University of Science and Technology, Wuhan 430074, People's Republic of China}

\begin{abstract}
Mechanical Wigner negativity is a stringent signature of nonclassical motion, yet its heralded preparation remains challenging. Here we show that interference between coherent input light and emitter radiation provides a phase-sensitive resource for generating mechanical Wigner negativity. We consider a driven two-level system (TLS) longitudinally coupled to a mechanical mode with strength $g$ and radiatively coupled to a monitored waveguide at rate $\gamma$. Coherent displacement of the detected output controls the photon-counting measurement without altering the unconditional dynamics. At $g/\gamma=0.8$, canceling the direct coherent-input contribution yields no resolved mechanical Wigner negativity, whereas retaining it yields an integrated negative volume of $\Nm\simeq0.0118$. More strikingly, at $g/\gamma=1$, optimizing a complex detector displacement enhances $\Nm$ from $0.0168$ to $0.0292$, an increase of approximately $74\%$, while maintaining a comparable click rate. We identify the underlying TLS-mechanics coherence contributions and derive an exact criterion for the appearance of Wigner negativity. Our study establishes phase-sensitive photodetection interference as a control resource for heralded mechanical nonclassicality.
\end{abstract}
\maketitle

\noindent\textit{Introduction}---A negative Wigner function is a stringent phase-space signature of nonclassical motion. In mechanical systems, generating such states remains demanding because the preparation must compete with dissipation and thermal noise. Photodetection offers a conditional resource: the observed click selects a non-Gaussian subset of the mechanical ensemble. Heralded single-phonon preparation was proposed in cavity optomechanics~\cite{Galland2014}, while phonon addition and subtraction have been demonstrated in mechanical platforms~\cite{Patel2021,Enzian2021}.
A recent superconducting quantum-acoustic experiment has also demonstrated Wigner-negative mechanical states~\cite{Marti2024}. Not every non-Gaussian operation, however, automatically leads to a negative Wigner distribution.

A continuously driven two-level system (TLS) in a single-ended waveguide can produce Wigner-negative optical resonance fluorescence~\cite{Quijandria2018,Strandberg2019}. More generally, the conditional evolution of an open quantum system depends on how its output field is measured \cite{WisemanMilburn1993}, while interference with a coherent reference has been proposed in photon-counting measurements of optical phase space \cite{BanaszekWodkiewicz1996}. Displacing an already prepared optical state translates its Wigner distribution and preserves its integrated negativity. Here the displacement instead precedes photon counting; it changes the measurement instrument acting on a separate, longitudinally coupled mechanical mode. Unlike prior qubit postselection and cavity-based phonon operations or continuous-wave photodetection proposals~\cite{Ashhab2010,Das2017,Hahn2019,Wise2024,Bertel2025,Bordin2026}, the present mechanism tunes the photon-counting interference itself while probing a distinct mechanical subsystem. We ask whether such a single-click instrument can create and enhance mechanical Wigner negativity while keeping $g/\gamma\le1$, where $g$ is the longitudinal TLS-mechanics coupling strength and $\gamma$ is the TLS radiative decay rate into the monitored waveguide.

In this Letter, we demonstrate that interference in photon counting provides a means of engineering the measurement backaction responsible for heralded mechanical Wigner negativity in a driven waveguide-coupled TLS interacting with a mechanical oscillator. The detected field combines coherent-input and TLS-emission amplitudes, whose interference acts on correlations in the steady-state TLS-mechanics state without modifying the unconditional dynamics. We show that the resulting coherence contribution can generate a Wigner-negative mechanical state even when cancellation of the coherent background yields no resolved negativity. Crucially, allowing a complex detector displacement provides access to distinct quadratures of the TLS-mechanics coherence, enabling a substantial phase-sensitive enhancement beyond real-amplitude tuning while maintaining a comparable heralding rate. We further yield a criterion for the emergence of Wigner negativity and examine the robustness of the mechanism under representative imperfections.

\begin{figure*}[t]
\centering\includegraphics[width=.96\textwidth]{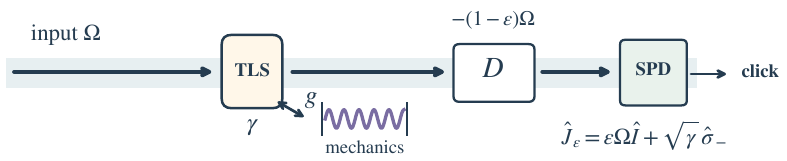}
\caption{\label{fig1}Schematic of a waveguide-coupled TLS interacting longitudinally with a mechanical mode at coupling strength $g$.
 $\gamma$ is the monitored radiative decay rate and $\Omega$ is the coherent input-field amplitude. An optical displacement stage ($D$) applies $-(1-\varepsilon)\Omega$ to the outgoing field before it reaches a single-photon detector (SPD). The limits $\varepsilon=0$ and $\varepsilon=1$
correspond to cancellation of the direct coherent-input contribution and undisplaced output counting, respectively. The residual coherent-input and TLS-emission amplitudes interfere in the photon-counting operator. The displacement changes the click-conditioned mechanical state without affecting the unconditional TLS-mechanics dynamics.}
\end{figure*}

\noindent\textit{Model and conditional photodetection}---We consider the single-port geometry of Fig.~\ref{fig1}. With $\hat{P}_e=|e\rangle\langle e|=\hat{\sigma}_+\hat{\sigma}_-$, the TLS and mechanical operators obey $\hat{\sigma}_-=|g\rangle\langle e|$ and $[\hat{b},\hat{b}^\dagger]=1$. In a frame rotating with the coherent drive, the system Hamiltonian has form (taking $\hbar=1$)~\cite{Spinnler2024}
\begin{equation}
\hat{H}=\Delta \hat{P}_e+\omega_m \hat{b}^\dagger \hat{b}+g\hat{P}_e(\hat{b}+\hat{b}^\dagger)
-i\sqrt\gamma\,\Omega(\hat{\sigma}_+-\hat{\sigma}_-).
\label{eq1}
\end{equation}
Here $\Delta=\omega_{\mathrm{TLS}}-\omega_{\mathrm{L}}$ is the bare TLS-drive detuning, where $\omega_{\mathrm{TLS}}$ and $\omega_{\mathrm{L}}$
are the bare TLS transition and drive frequencies, respectively. $\omega_m$ is the mechanical frequency, with $\hat{b}$ denoting the phonon annihilation operator, and $g$ characterizes the excited-state-dependent mechanical displacement coupling. $\gamma$ is the radiative decay rate into the monitored waveguide. We take the coherent input amplitude $\Omega$ to be real, with incident photon flux $\Omega^2$. The model employs the local Lindblad master equation~\cite{Lindblad1976,Agarwal2012}
\begin{align}
\dot{\hat{\rho}}={\cal L}\hat{\rho}={}&-i[\hat{H},\hat{\rho}]+\gamma\De[\hat{\sigma}_-]\hat{\rho}\nonumber\\
&+\kappa_m(\bar n_m+1)\De[\hat{b}]\hat{\rho}+\kappa_m\bar n_m\De[\hat{b}^\dagger]\hat{\rho},
\label{eq2}
\end{align}
where $\hat{\rho}$ is the joint TLS-mechanics density operator and $\De[\hat{c}]\hat{\rho}=\hat{c}\hat{\rho} \hat{c}^\dagger-\{\hat{c}^\dagger \hat{c},\hat{\rho}\}/2$. $\kappa_m$ stands for the mechanical damping rate, and $\bar n_m$ denotes the mean thermal occupation of the mechanical bath. Unless stated otherwise, we use $\gamma$ as the frequency unit and set $\Delta/\gamma=0.8$, $\omega_m/\gamma=1$, $\Omega^2/\gamma=1/8$, and $\kappa_m/\gamma=0.04$. $\bar n_m$, and additional TLS losses $\gamma_{loss}$ and dephasing $\gamma_\phi$ are set to zero, yet finite $\bar n_m$, $\gamma_{loss}$, and $\gamma_\phi$ will be discussed below. We compute the joint steady state, $\mathcal L\hat{\rho}_{am}^{\rm ss}=0$, with $0\le g/\gamma\le1$.

The input-output relation~\cite{Gardiner1985} is described by $\hat{a}_{\rm out}(t)=\Omega+\hat{\xi}(t)+\sqrt\gamma\,\hat{\sigma}_-(t)$, with $\hat{\xi}$ denoting vacuum fluctuations. A coherent displacement by $-(1-\epsilon)\Omega$ immediately before ideal photon counting implements
\begin{equation}
\hat{J}_\epsilon=\epsilon\Omega \hat{I}+\sqrt\gamma\,\hat{\sigma}_-,\qquad 0\le\epsilon\le1.
\label{eq3}
\end{equation}
Here $\varepsilon$ is the real residual coherent-input amplitude fraction at the detector and $\hat{I}$ is the identity operator. The output displacement changes the measurement instrument without modifying the unconditional TLS-mechanics dynamics. Thus $\epsilon=1$ directly counts the full output, while $\epsilon=0$ cancels the coherent input contribution at the detector, without generically eliminating elastic TLS radiation. Within the quantum-jump description of photodetection~\cite{WisemanMilburn1993,PlenioKnight1998}, the reduced mechanical state conditioned on a single detected click is given by
\begin{equation}
\hat{\rho}_m^{(\epsilon)}=\frac{\Tr_a(\hat{J}_\epsilon\hat{\rho}_{am}^{\rm ss}\hat{J}_\epsilon^\dagger)}
{\Tr_{am}(\hat{J}_\epsilon^\dagger \hat{J}_\epsilon\hat{\rho}_{am}^{\rm ss})},
\label{eq4}
\end{equation}
where $\Tr_a$ and $\Tr_{am}$ denote traces over the TLS and joint TLS-mechanics Hilbert spaces, respectively. The numerator is formed before tracing over the TLS, retaining the TLS-mechanics correlations used by the measurement. For an ideal single monitored port, the click rate $R_\varepsilon = \operatorname{Tr}_{am}(\hat{J}_\varepsilon^\dagger \hat{J}_\varepsilon \hat{\rho}_{am}^{\rm ss})$ follows from the steady-state population balance as
\begin{equation}
R_\epsilon=\epsilon^2\Omega^2+(1-\epsilon)\gamma \langle\hat{P}_e\rangle_{\rm ss},
\label{eq5}
\end{equation}
where $\langle\hat{P}_e\rangle_{\rm ss}=\operatorname{Tr}_{am}(\hat{P}_e \hat{\rho}_{am}^{\rm ss})$, so $R_1=\Omega^2$ even though the click-conditioned state varies with $g$ and $\Delta$. The photodetection Kraus operator, the
post-click normalization, and the exact single-port click-rate identity are derived in Secs.~S2 and S3 of the Supplemental Material (SM)~\cite{Supplement}.

Following Refs.~\cite{Quijandria2018,Strandberg2019,Royer1977,Kenfack2004}, we quantify the mechanical nonclassicality by the Wigner function
\begin{eqnarray}
W_m(\beta)\equiv W_m^{(\epsilon)}(\beta)=\frac{2}{\pi}\Tr_m[\hat{\rho}_m^{(\epsilon)}\hat{D}(2\beta)(-1)^{\hat{b}^\dagger \hat{b}}],
\label{eq6}
\end{eqnarray}
or the Wigner negative volume
\begin{eqnarray}
\Nm=\int d^2\beta\,\max\{-W_m(\beta),0\},
\label{eq7}
\end{eqnarray}
where $\beta\in\mathbb C$ is the mechanical phase-space coordinate, and $\hat{D}(2\beta)=\exp(2\beta \hat{b}^{\dagger}-2\beta^{*}\hat{b})$ denotes the mechanical displacement operator. $W_m(\beta)<0$ or $\Nm>0$ stands for a Wigner-negative nonclassical state; an ideal $|1\rangle$ state has $\Nm=2e^{-1/2}-1\simeq0.21306$.

\begin{figure*}[t]
\centering\includegraphics[width=\textwidth]{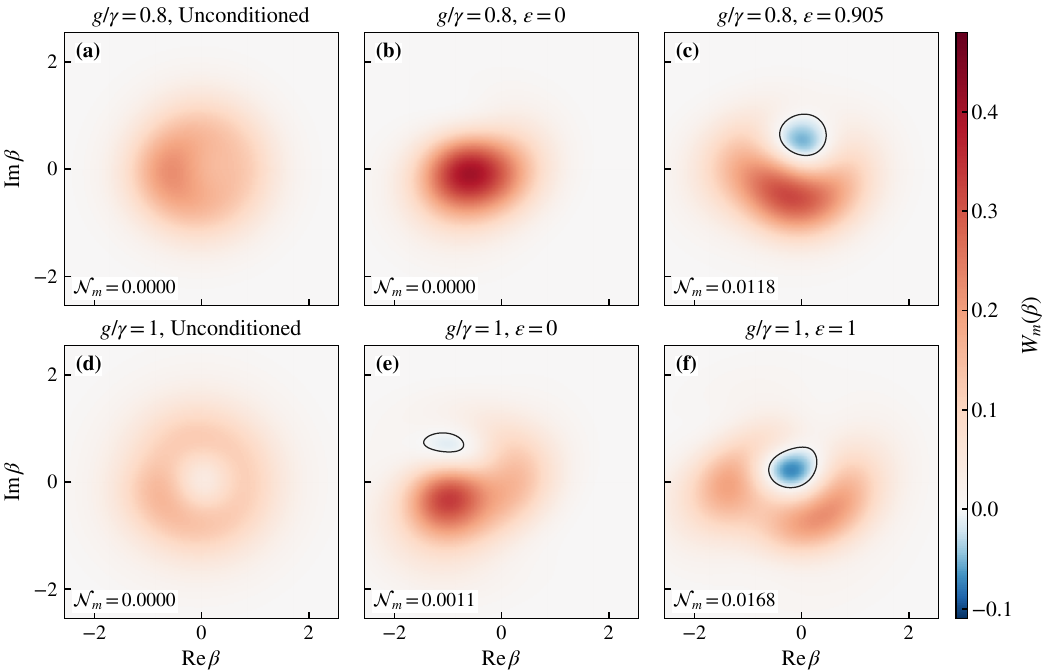}
\caption{\label{fig2}Calculated mechanical Wigner distributions at $\Delta/\gamma=0.8$, $\bar n_m=0$, and $\kappa_m/\gamma=0.04$. Top: $g/\gamma=0.8$ for (a) the unconditional state, (b) $\epsilon=0$, and (c) $\epsilon=0.905$. Bottom: $g/\gamma=1.0$ for (d) the unconditional state, (e) $\epsilon=0$, and (f) $\epsilon=1$. Dark contours mark zero crossings. The same color scale applies to all six panels. All calculations obey $g/\gamma\le1$.}
\end{figure*}

\noindent\textit{Mechanical Wigner negativity from detection interference}---Figure~\ref{fig2} compares the unconditional and click-conditioned mechanical Wigner distributions at $\Delta/\gamma=0.8$ for two representative coupling strengths, $g/\gamma=0.8$ and $1$. Both unconditioned mechanical steady states have nonnegative Wigner functions within the resolved phase-space grid. At $g/\gamma=0.8$, complete input-background cancellation ($\epsilon=0$) yields no resolved negative volume, whereas retaining most of the coherent amplitude ($\epsilon=0.905$) creates $\Nm\simeq0.0118$. At $g/\gamma=1$, residual amplitude $\epsilon=0$ gives only $\Nm\simeq0.0011$, while the undisplaced full-output click gives $\Nm\simeq0.0168$, about fifteen times larger. These are measurement-conditioned mechanical, not optical, Wigner functions. A coherent optical background is often removed before photon counting to isolate TLS radiation. This comparison shows that the coherent background in the detected output can assist, rather than hinder, the heralding of Wigner-negative mechanical motion.

\begin{figure*}[t]
\centering\includegraphics[width=0.98\textwidth]{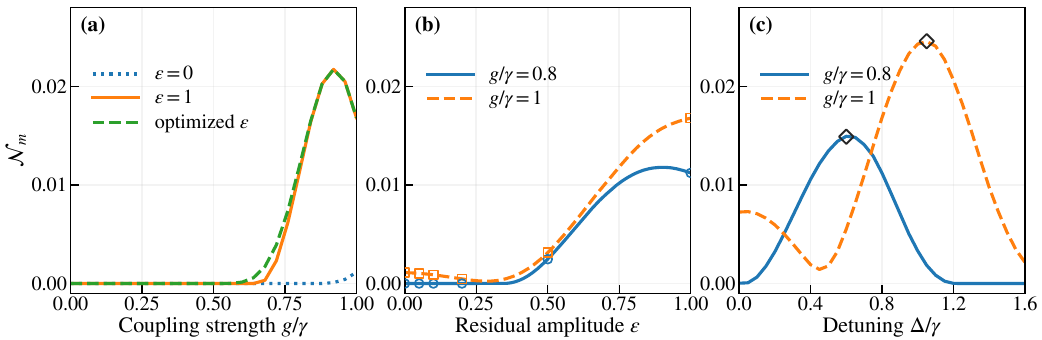}
\caption{\label{fig3}Control of heralded mechanical Wigner negativity. (a) $\mathcal{N}_m$ versus $g/\gamma$ at $\Delta/\gamma=0.8$ for $\varepsilon=0$, $\varepsilon=1$, and a discrete optimization over real $\varepsilon\in[0,1]$. (b) Dependence on $\varepsilon$ for $g/\gamma=0.8$ and $1$ at fixed $\Delta/\gamma=0.8$. Open markers represent direct numerical results obtained from finite-Fock Lindblad calculations and Wigner integration, while solid curves use a quadratic-in-$\epsilon$ decomposition of the unnormalized conditional state, followed by
normalization with the corresponding click rate $R_\epsilon$. (c) Detuning dependence for direct output counting ($\varepsilon=1$). Diamonds mark the improved direct-counting points at $(g/\gamma,\Delta/\gamma) =(0.8,0.60)$ and $(1,1.05)$.}
\end{figure*}

Writing the steady-state joint density matrix in TLS blocks $\hat{\rho}_{ij}=\langle i|\hat{\rho}_{am}^{\rm ss}|j\rangle$, $i,j=e,g$, the unconditional mechanical steady state is $\hat{\rho}_m^{\rm ss}=\Tr_a(\hat{\rho}_{am}^{\rm ss})=\hat{\rho}_{ee}+\hat{\rho}_{gg}$. The normalized click-conditioned mechanical state then reads
\begin{align}
\hat{\rho}_m^{(\epsilon)}
=\frac{
\epsilon^2\Omega^2\hat{\rho}_m^{\rm ss}
+\epsilon\Omega\sqrt{\gamma}(\hat{\rho}_{eg}+\hat{\rho}_{ge})
+\gamma\hat{\rho}_{ee}
}{R_\epsilon}.
\label{eq8}
\end{align}
The three terms in the numerator represent the unconditional mechanical marginal, the TLS-mechanics coherence, and the excited-state-conditioned mechanical block, respectively. Specifically, at $g/\gamma=0.8$, the first and third terms in Eq.~\eqref{eq8} have nonnegative Wigner representations on the resolved grid, as shown by Figs.~\ref{fig2}(a) and \ref{fig2}(b). Since the total click-conditioned state in Fig.~\ref{fig2}(c) is Wigner negative, the TLS-coherence interference term proportional to $\hat{\rho}_{eg}+\hat{\rho}_{ge}$ must overcome the other two contributions locally. A pointwise decomposition of these contributions, which identifies the negative interference term, is presented in Sec.~S5 and Fig.~S1 of the SM~\cite{Supplement}. For $g/\gamma=1$, weak negativity survives even for $\varepsilon=0$, so the interference term enhances rather than universally creates mechanical negativity. If the stationary joint state are factorized, a TLS-only click would leave the mechanical marginal unchanged. The observed measurement dependence therefore requires TLS-mechanics correlations but does not by itself establish initial entanglement.

\begin{table}[b]
\caption{\label{tab1}Representative integrated mechanical Wigner negative volumes $\mathcal{N}_m$ and ideal photon-counting rates $R_\varepsilon/\gamma$ for selected parameter sets. The first three rows use the fixed detuning $\Delta/\gamma=0.8$, while the last two illustrate
detuning-tuned configurations. Common parameters are $\Omega^2/\gamma=1/8$, $\omega_m/\gamma=1$, $\kappa_m/\gamma=0.04$, and $\bar n_m=0$. A zero entry indicates no numerically resolved Wigner negativity.}
\begin{ruledtabular}
\begin{tabular}{ccccc}
$g/\gamma$&$\Delta/\gamma$&$\epsilon$&$\Nm$&$R_\epsilon/\gamma$\\\hline
0.80&0.80&0&0&0.12867\\
0.80&0.80&0.905&0.01179&0.11460\\
1.00&0.80&1&0.01677&0.12500\\
0.80&0.60&1&0.01490&0.12500\\
1.00&1.05&0.96&0.02471&0.11931\\
\end{tabular}
\end{ruledtabular}
\end{table}

\noindent\textit{Detection interference and detuning control}---Figure~\ref{fig3}(a) compares the mechanical Wigner negativity for $\varepsilon=0$, $\varepsilon=1$, and a discrete optimization over real $0\leq\varepsilon\leq1$, with $0\leq g/\gamma\leq1$ and $\Delta/\gamma=0.8$. The direct-counting curve exhibits a maximum near $g/\gamma=0.92$, where $\Nm\simeq0.0217$. At a fixed detuning, the dependence on $\varepsilon$ is nonmonotonic [Fig.~\ref{fig3}(b)]: for $g/\gamma=0.8$, a shallow maximum $\mathcal{N}_m\simeq0.0118$ occurs near $\varepsilon=0.905$, about $5\%$ above the value at $\varepsilon=1$; for $g/\gamma=1$, the maximum over this interval occurs at $\varepsilon=1$ (cf. Table~\ref{tab1}). As evident from Eq.~\eqref{eq8}, changing $\varepsilon$ modifies the relative weights of the unconditional, coherence, and excited-state contributions, as well as their normalization. Consequently, complete cancellation of the coherent input is not generally optimal.

Detuning provides an additional control parameter [Fig.~\ref{fig3}(c)]. For direct output counting ($\varepsilon=1$), choosing $\Delta/\gamma=0.60$ at $g/\gamma=0.8$ yields $\Nm\simeq0.01490$, whereas $\Delta/\gamma=1.05$ at $g/\gamma=1$ gives $\Nm\simeq0.02459$. At the latter detuning, a small output-field displacement of $-0.04\Omega$, corresponding to $\varepsilon=0.96$, further increases the negative volume to $\Nm\simeq0.02471$. Representative parameter sets, together with their corresponding negative volumes and click rates, are summarized in Table~\ref{tab1}. These improvements are achieved without increasing $g$ above $\gamma$.

A polaron transformation suggests the effective detuning $\Delta_{\mathrm{pol}}= \Delta-g^2/\omega_m$. The direct-counting maximum near $g/\gamma=0.92$ at $\Delta/\gamma=0.8$ is close to the condition $\Delta_{\mathrm{pol}}=0$, which gives $g/\gamma=\sqrt{0.8}\simeq0.894$ for $\omega_m=\gamma$. Likewise, both detuning-tuned examples lie near the shifted TLS resonance. The precise extrema also depend on drive dressing, mechanical sidebands, dissipation, and measurement interference. Importantly, $R_1=\Omega^2$ is independent of $g$ and $\Delta$ in the ideal single-port model. The detuning-induced enhancement therefore reflects a change in the heralded mechanical state rather than an increased click rate. The given optima are obtained within the specified parameter ranges. The polaron transformation is detailed in Sec.~S6 of the SM~\cite{Supplement}, while the detuning-tuned mechanical Wigner distributions are shown in Fig.~S4 therein.

\noindent\textit{Phase-sensitive photodetection and Wigner negativity criterion}---The real-amplitude choices above follow the line $\alpha=\varepsilon\Omega$, $0\le\varepsilon\le1$. More generally, we consider a general complex detector amplitude $\alpha$, giving the photon-counting operator $\hat{J}_\alpha=\alpha \hat{I}+\sqrt{\gamma}\hat{\sigma}_-$; the physical output displacement is $\alpha-\Omega$. In terms of the TLS blocks in Eq.~\eqref{eq8}, the normalized clicked mechanical state becomes $\hat{\rho}_m^{(\alpha)}=[|\alpha|^2\hat{\rho}_m^{\rm ss}+\sqrt{\gamma}\,(\alpha^*\hat{\rho}_{eg}+\alpha\hat{\rho}_{ge})+\gamma\hat{\rho}_{ee}]/R_\alpha$,
with the click rate $R_\alpha=|\alpha|^2+2\sqrt{\gamma}\,\mathrm{Re}\!\left[\alpha^\ast\Tr_m(\hat{\rho}_{eg})\right]+\gamma\Tr_m(\hat{\rho}_{ee})$ and the normalized Wigner function $W_m(\beta)\equiv W_m^{(\alpha)}(\beta)=\widetilde W_m^{(\alpha)}(\beta)/R_\alpha$. Introducing the real Wigner transforms of the two diagonal contributions $W_{\rm ss}=\mathcal W[\hat\rho_m^{\rm ss}]$ and $W_{ee}=\mathcal W[\hat\rho_{ee}]$, and the generally complex transform of the off-diagonal TLS-mechanics block $W_{eg}=\mathcal W[\hat\rho_{eg}]$, due to linearity and $\mathcal W[\hat\rho_{ge}]=W_{eg}^*$, we have $\widetilde W_m^{(\alpha)}(\beta)=|\alpha|^2W_{\rm ss}(\beta)+2\sqrt\gamma\,\mathrm{Re}[\alpha^*W_{eg}(\beta)]+\gamma W_{ee}(\beta)$. Because $R_{\alpha}>0$ whenever the click-conditioned state is defined, the sign of the normalized Wigner function $W_m^{(\alpha)}(\beta)$ is identical to the sign of $\widetilde W_m^{(\alpha)}(\beta)$. Hence, for $W_{\rm ss}(\beta)>0$, a negative normalized Wigner value, $W_m^{(\alpha)}(\beta)<0$, occurs at the phase-space point $\beta$ if and only if
\begin{equation}
|W_{eg}(\beta)|^2>W_{\rm ss}(\beta)W_{ee}(\beta).
\label{eq:local_criterion}
\end{equation}
The exact minimization of $W_m^{(\alpha)}(\beta)$ over complex $\alpha$ involves a generalized Rayleigh-quotient problem \cite{Longsine1980}, although Eq.~\eqref{eq:local_criterion} gives the existence condition for a negative value. A detailed derivation is provided in Sec.~S9 of the SM~\cite{Supplement}. The corresponding minimizer of the unnormalized numerator is $\alpha_{\min}(\beta)=-\sqrt\gamma\,W_{eg}(\beta)/W_{\rm ss}(\beta)$. For unrestricted real $\alpha$, only $[\operatorname{Re}W_{eg}(\beta)]^2$ enters the minimum and complex control additionally exploits $[\operatorname{Im}W_{eg}(\beta)]^2$. It is shown that the complex amplitude of a photon-counting displacement selects distinct TLS-mechanics coherence quadratures while leaving unconditional evolution unchanged.

\begin{figure}[t]
\centering\includegraphics[width=\columnwidth]{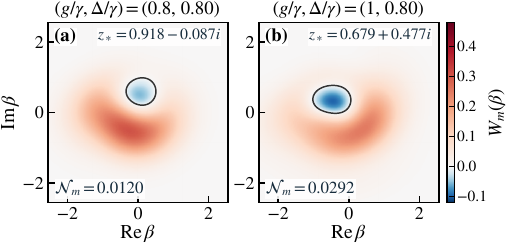}
\caption{\label{fig4}Calculated mechanical Wigner distributions at the complex-displacement optima of the fixed-detuning benchmark $\Delta/\gamma=0.8$. (a) $g/\gamma=0.8$, with $z_\ast=\alpha/\Omega\simeq0.918-0.087i$. (b) $g/\gamma=1$, with $z_\ast\simeq0.679+0.477i$. The integrated negative volumes are $\Nm\simeq0.01198$ and $\Nm\simeq0.02917$, respectively, and are shown inside the panels. The gray contour marks $W_m(\beta)=0$. At the phase-space minimum of each panel, Eq.~\eqref{eq:local_criterion} is satisfied, consistent with the appearance of Wigner negativity.}
\end{figure}

Figure~\ref{fig4} displays the normalized mechanical Wigner functions at the complex-displacement optima of the fixed-detuning benchmark $\Delta/\gamma=0.8$. For $g/\gamma=0.8$, the optimum is $z_\ast\equiv \alpha/\Omega\simeq0.918-0.087i$ and gives $W_{m, min}^{(\alpha)}\simeq-0.05274$ and $\Nm\simeq0.01198$. For $g/\gamma=1$, the optimum is $z_\ast\simeq0.679+0.477i$ and gives $W_{m, min}^{(\alpha)}\simeq-0.09616$ and $\Nm\simeq0.02917$. In both panels, evaluating Eq.~\eqref{eq:local_criterion} at the phase-space minimum of the plotted Wigner function yields a positive value, confirming consistency between the local criterion and the observed negative region. Obviously, at $g/\gamma=1$ and $\Delta/\gamma=0.8$, the optimized displacement $z_\ast\simeq0.679+0.477i$ increases the mechanical Wigner negative volume from $\Nm\simeq0.01677$ for direct counting to $0.02917$, an enhancement of approximately $73.9\%$. This improvement is achieved without reducing the ideal click rate, which changes from $R_1/\gamma=0.12500$ to $R_\alpha/\gamma\simeq0.12659$. The corresponding phase-sensitive optimization is illustrated in Fig.~S6(b) and summarized in Table~SII of the SM~\cite{Supplement}. Extending the real displacement amplitude beyond its original interval yields only a marginal improvement, demonstrating that the pronounced enhancement originates from phase-sensitive interference rather than amplitude optimization alone. At the detuning-tuned points $(g/\gamma,\Delta/\gamma)=(0.8,0.60)$ and $(1,1.05)$, complex optimization yields $\Nm\simeq0.01624$ and $0.02582$, respectively. These results establish the detector phase as an additional control parameter whose effect depends nontrivially on detuning.

\noindent\textit{Experimental prospects}---A superconducting electromechanical architecture offers a concrete route toward phase-sensitive mechanical-state heralding. Recent superconducting electromechanical experiments~\cite{Bera2024} and fluxonium-based device proposals~\cite{Nongthombam2026} motivate a flux-sensitive qubit coupled to a mechanically compliant loop, in which motion modulates the qubit transition frequency. Fluxonium-phonon coupling, flux-mediated electromechanics, and intrinsic longitudinal circuit interactions have been demonstrated in distinct devices~\cite{Lee2023,Rodrigues2019,Potts2025}. Combining these ingredients would require increasing the longitudinal coupling toward $g/\omega_m=0.8$--$1$ while maintaining a predominantly monitored radiative channel. The qubit's flux responsivity, displacement-to-flux transduction, mechanical mass, and mode frequency provide identifiable design parameters; a lower $\omega_m$ must be accompanied by stronger mechanical cooling. The coherent output displacement acts downstream of the TLS, so the detector phase can be tuned without changing the unconditional source dynamics. Advances in microwave single-photon counting~\cite{Balembois2024,Basset2026,Haldar2024} provide a starting point for the measurement stage, while the finite lifetime of the heralded negativity sets a stringent target for conditional readout. Coupling benchmarks, bath-model requirements, and a staged implementation strategy are detailed in Sec.~S10 of the SM~\cite{Supplement}.

In order to assess specific source imperfections, we include unmonitored radiative decay $\gamma_{\mathrm{loss}}$ and pure dephasing $\gamma_\phi$. At the monitored branching fraction $\beta_{\mathrm{wg}}=\gamma/(\gamma+\gamma_{\mathrm{loss}})=0.9$ and $\gamma_\phi/\gamma=0.03$, the predicted negative volume decreases from $0.0118$ to approximately $0.0081$ for $(g/\gamma,\Delta/\gamma,\varepsilon)=(0.8,0.8,0.905)$ and from $0.0246$ to approximately $0.0180$ for $(g/\gamma,\Delta/\gamma,\varepsilon)=(1,1.05,1)$. A separate combined-imperfection benchmark at $(g/\gamma,\Delta/\gamma)=(1,0.8)$ retains $\Nm\simeq0.00996$ with the fixed complex displacement, compared with $0.00334$ for direct counting, even when $\bar n_m=1$, $\beta_{\mathrm{wg}}=0.9$, and $\gamma_\phi/\gamma=0.03$ (Table~SIII of the SM~\cite{Supplement}). These results identify experimentally testable performance benchmarks for phase-sensitive detection. The influence of false triggers, collection efficiency, and the required readout timescale is analyzed in Sec.~S10 of the SM.

\noindent\textit{Conclusion}---Our work has identified a distinction between modifying the system dynamics and modifying the measurement that heralds a mechanical state. Displacing the detected output field changes how TLS-mechanics coherences contribute to the click-conditioned mechanical state, allowing photodetection interference to generate or enhance Wigner negativity. The phase of a complex detector displacement provides an additional control parameter beyond real-amplitude tuning, yielding a substantial enhancement of the negative volume without reducing the ideal click rate at the representative benchmark. From the TLS-mechanics coherence blocks, an exact pointwise criterion is derived for the appearance of negative mechanical Wigner values under an adjustable complex counting amplitude, exposing the advantage of the otherwise inaccessible coherence quadrature. Our findings demonstrate how engineering the detection process can provide control over non-Gaussian mechanical states without altering the underlying system dynamics.

\noindent\textit{Acknowledgments}---We acknowledge Ying Wu and Xin-You L\"{u} for useful discussions. The present research is supported in part by the National Natural Science Foundation of China through Grant No.\,12275092.

\noindent\textit{Data availability}---There are no publicly available research data or software supporting this manuscript. Requests for further information or data should be sent to the authors.

\end{document}


\title{Supplemental Material for ``Photodetection Interference Engineers Mechanical Wigner Negativity''}
\author{Jiahua Li}\email{huajia\_li@126.com}
\affiliation{School of Physics, Huazhong University of Science and Technology, Wuhan 430074, People's Republic of China}
\maketitle
\renewcommand{\thefigure}{S\arabic{figure}}
\renewcommand{\thetable}{S\Roman{table}}
\renewcommand{\theequation}{S\arabic{equation}}

\setcounter{secnumdepth}{2}
\renewcommand{\thesection}{S\arabic{section}}
\renewcommand{\thesubsection}{\Alph{subsection}}

This Supplemental Material provides detailed theoretical derivations, numerical analyses and convergence tests, and further examines phase-sensitive measurement control, robustness against nonidealities, and experimental feasibility supporting the Letter. Unless otherwise stated, we consider $0\leq g/\gamma\leq1$, continuous coherent driving, a single monitored Markovian output channel, and a local thermal Lindblad bath for the mechanical mode. The real-displacement analysis uses a residual detector amplitude $\alpha=\varepsilon\Omega$ with $0\leq\varepsilon\leq1$, while we also extend the photon-counting operator to a complex amplitude $\alpha$ and examine phase-sensitive control of mechanical Wigner negativity and click rates. From the two-level system (TLS) and mechanics coherence blocks we derive an exact pointwise criterion for the appearance of negative mechanical Wigner values under an adjustable complex counting amplitude, exposing the advantage of the otherwise inaccessible coherence quadrature. We further present the conditional-state derivation, Wigner decomposition, polaron detuning shift, numerical convergence, and separate sensitivity tests for thermal occupation, unmonitored TLS loss, pure dephasing, and false clicks. A representative combined-imperfection benchmark is included in the end.

\section{Physical model and joint steady state}\label{S1}
The Hilbert space is $\mathcal H_a\otimes\mathcal H_m$, with the basis of the TLS ordered as $\{|e\rangle,|g\rangle\}$ where $|e\rangle$ denotes an upper excited state and $|g\rangle$ denotes a lower ground state, and the mechanical oscillator ordered as $\{|0\rangle,|1\rangle,\ldots,|N_{\rm cutoff}-1\rangle\}$, where $|N_{\rm cutoff}-1\rangle$ represents the phonon Fock state with phonon number $N_{\rm cutoff}-1$. Setting $\hbar=1$, the system Hamiltonian in a reference frame rotating at the drive frequency can be written as
\begin{equation}
\begin{aligned}
\hat{H}={}&\Delta \hat{P}_e+\omega_m \hat{b}^\dagger \hat{b}+g\hat{P}_e(\hat{b}+\hat{b}^\dagger)\\
&-i\sqrt\gamma\Omega(\hat{\sigma}_+-\hat{\sigma}_-),\\
\hat{P}_e={}&\hat{\sigma}_+\hat{\sigma}_-.
\end{aligned}
\label{eq:S_H}
\end{equation}
Here, $\Delta=\omega_{\rm TLS}-\omega_L$ is the bare TLS-drive detuning with $\omega_{\mathrm{TLS}}$ and $\omega_{\mathrm{L}}$
being the bare TLS transition and drive frequencies, respectively, $\omega_m$ is the mechanical frequency, and $g$ denotes the longitudinal
TLS-mechanics coupling strength. The operators $\hat{b}$ and $\hat{\sigma}_-=|g\rangle\langle e|$ are the mechanical annihilation and TLS lowering operators, respectively, with $\hat{\sigma}_+=\hat{\sigma}_-^\dagger$. The coherent input drive amplitude $\Omega$ is taken to be real, with incident photon flux $\Omega^2$, and $\gamma$ is the radiative decay rate into the monitored waveguide. The collapse operators are $\hat{c}_{\rm wg}=\sqrt\gamma\hat{\sigma}_-$, $\hat{c}_{m-}=\sqrt{\kappa_m(\bar n_m+1)}\,\hat{b}$, and $\hat{c}_{m+}=\sqrt{\kappa_m\bar n_m}\,\hat{b}^\dagger$ (the last is omitted if $\bar n_m=0$). Finally, $\kappa_m$ is the mechanical damping rate and $\bar n_m$ is the mean thermal occupation of the mechanical bath. The Liouvillian takes the standard Lindblad form~\cite{Lindblad1976,Agarwal2012}
\begin{equation}
\mathcal L\hat{\rho}=-i[\hat{H},\hat{\rho}]+\sum_k\left(\hat{c}_k\hat{\rho} \hat{c}_k^\dagger-\frac12\{\hat{c}_k^\dagger \hat{c}_k,\hat{\rho}\}\right).
\label{eq:S_L}
\end{equation}
The joint steady state is obtained by solving $\mathcal L\hat{\rho}_{am}^{\rm ss}=0$ and $\Tr_{am}(\hat{\rho}_{am}^{\rm ss})=1$ with $\Tr_{am}$ denoting the trace over the joint TLS-mechanics system. It is important to retain the complete joint state, since the subsequent photodetection acts on TLS-mechanics correlations.

\section{Photon-counting instrument and conditional states}\label{S2}
We assume that a coherent input waveguide field with amplitude $\Omega$ is applied, so for a short time bin $dt$, the incoming single-photon amplitude is $\Omega\sqrt{dt}$. In the same monitored channel, the TLS contributes $\sqrt\gamma\hat{\sigma}_-\sqrt{dt}$. If the detector cannot distinguish these alternatives, their amplitudes sum, consistent with input--output theory~\cite{GardinerCollett1985}. A coherent displacement $-(1-\varepsilon)\Omega$ on the outgoing mode, as used in displacement-based photon counting~\cite{BanaszekWodkiewicz1996}, gives the click Kraus operator
\begin{equation}
\begin{aligned}
\hat{M}_{1,\epsilon}&=\sqrt{dt}\,\hat{J}_\epsilon+O(dt^{3/2}),\\
\hat{J}_\epsilon&=\epsilon\Omega \hat{I}+\sqrt\gamma\hat{\sigma}_-,
\qquad 0\le\epsilon\le1.
\end{aligned}
\label{eq:S_J}
\end{equation}
Here, $\epsilon$ denotes the real fraction of the coherent-input amplitude remaining at the detector, and $\hat{I}$ is the identity operator on
the joint TLS-mechanics Hilbert space. The unnormalized clicked joint density matrix is $dt\,\hat{J}_\epsilon\hat{\rho}_{am}^{\rm ss}\hat{J}_\epsilon^\dagger$. The probability of observing a click in $dt$ is
\begin{equation}
p_\epsilon(dt)=dt\,\Tr_{am}(\hat{J}_\epsilon^\dagger \hat{J}_\epsilon\hat{\rho}_{am}^{\rm ss})+O(dt^2)=dt\,R_\epsilon+O(dt^2).
\label{eq:S_p}
\end{equation}
The normalized joint and mechanical post-click states follow from the conditional quantum-jump update~\cite{Dalibard1992,PlenioKnight1998} and are, respectively,
\begin{equation}
\hat{\rho}_{am}^{(\epsilon)}=\frac{\hat{J}_\epsilon\hat{\rho}_{am}^{\rm ss}\hat{J}_\epsilon^\dagger}{R_\epsilon},\qquad
\hat{\rho}_m^{(\epsilon)}=\frac{\Tr_a(\hat{J}_\epsilon\hat{\rho}_{am}^{\rm ss}\hat{J}_\epsilon^\dagger)}{R_\epsilon}.
\label{eq:S_cond}
\end{equation}
The equivalent formula $R_\epsilon=\Tr_m[\Tr_a(\hat{J}_\epsilon\hat{\rho}_{am}^{\rm ss}\hat{J}_\epsilon^\dagger)]$ follows because $\Tr_{am}(\hat{X})=\Tr_m(\Tr_a\hat{X})$ for every trace-class operator $\hat{X}$. This rearrangement of the normalization is exact, while tracing out the TLS before the click generally loses the information needed to calculate the click-conditioned mechanical state. Here, $\Tr_a$ and $\Tr_m$ denote partial traces over the TLS and mechanical subsystems, respectively. Notice that, the normalized click-conditioned states are defined for a nonzero click rate, $R_\epsilon>0$. To make the invariance of the unconditional dynamics explicit, the click and complementary no-click maps over a short time interval $dt$ can be written as $\mathcal M_1^{(\epsilon)}(\hat{\rho})=dt\,\hat{J}_\epsilon\hat{\rho} \hat{J}_\epsilon^\dagger+O(dt^2)$ and
$\mathcal M_0^{(\epsilon)}(\hat{\rho})=\hat{\rho}+dt\left[\mathcal L\hat{\rho}-\hat{J}_\epsilon\hat{\rho} \hat{J}_\epsilon^\dagger\right]+O(dt^2)$. Their sum recovers $\hat{\rho}+dt\,\mathcal L\hat{\rho}+O(dt^2)$, independently of $\epsilon$.

For clarity, we write the steady state in the TLS basis as $\hat{\rho}_{am}^{\rm ss}=\left(\begin{smallmatrix}\hat{\rho}_{ee}&\hat{\rho}_{eg}\\\hat{\rho}_{ge}&\hat{\rho}_{gg}\end{smallmatrix}\right)$, where each $\hat{\rho}_{ij}=\langle i|\hat{\rho}_{am}^{\rm ss}|j\rangle$ ($i,j=g,e$) is a mechanical operator. So, the unconditional mechanical steady state is $\hat{\rho}_m^{\rm ss}=\Tr_a(\hat{\rho}_{am}^{\rm ss})=\hat{\rho}_{ee}+\hat{\rho}_{gg}$ with $\Tr_m(\hat{\rho}_m^{\rm ss})=1$. Introducing $\hat{I}_m$ for the identity operator on the mechanical Hilbert space, we have
\begin{equation}
\hat{J}_\epsilon=\begin{pmatrix}\epsilon\Omega \hat{I}_m&0\\\sqrt\gamma \hat{I}_m&\epsilon\Omega \hat{I}_m\end{pmatrix}.
\end{equation}
The two multiplications in $\hat{J}_\epsilon\hat{\rho}_{am}^{\rm ss}\hat{J}_\epsilon^\dagger$ produce diagonal mechanical blocks
\begin{align}
 \hat{X}_{ee}&=\epsilon^2\Omega^2\hat{\rho}_{ee},\\
 \hat{X}_{gg}&=\gamma\hat{\rho}_{ee}+\epsilon\Omega\sqrt\gamma(\hat{\rho}_{eg}+\hat{\rho}_{ge})+\epsilon^2\Omega^2\hat{\rho}_{gg}.
\end{align}
Adding them gives the normalized mechanical state
\begin{equation}
\hat{\rho}_m^{(\epsilon)}=\frac{\widetilde{\hat{\rho}}_m^{(\epsilon)}}{\Tr_m(\widetilde{\hat{\rho}}_m^{(\epsilon)})},
\label{eq:NS_blocks}
\end{equation}
with
\begin{equation}
\widetilde{\hat{\rho}}_m^{(\epsilon)}=\epsilon^2\Omega^2(\hat{\rho}_{ee}+\hat{\rho}_{gg})
+\epsilon\Omega\sqrt\gamma(\hat{\rho}_{eg}
+\hat{\rho}_{ge})+\gamma\hat{\rho}_{ee}.
\label{eq:S_blocks}
\end{equation}
This representation possesses three physically distinct components: (i) the unconditioned mechanical marginal $\epsilon^2\Omega^2(\hat{\rho}_{ee}+\hat{\rho}_{gg})$, (ii) an TLS-mechanics interference term $\epsilon\Omega\sqrt\gamma(\hat{\rho}_{eg}+\hat{\rho}_{ge})$, and (iii) the mechanically resolved excited-state block $\gamma\hat{\rho}_{ee}$. It can be easily seen from Eq.~\eqref{eq:S_blocks} that, at $\epsilon=0$ only the last block remains, and $\hat{\rho}_m^{(0)}=\hat{\rho}_{ee}/\Tr_m(\hat{\rho}_{ee})$ when the click rate is nonzero. At $\epsilon=1$ the three components contribute in the proportions fixed by the full output field.

\section{Exact single-port click-rate identity}\label{S3}
We use $\langle \hat{A}\rangle=\Tr_{am}(\hat{A}\hat{\rho})$ for expectation values and $\langle \hat{A}\rangle_{\rm ss}=\Tr_{am}(\hat{A}\hat{\rho}_{am}^{\rm ss})$
for their steady-state values. For real $\Omega$, the population equation from Eq.~\eqref{eq:S_L} reads
\begin{equation}
\frac{d}{dt}\langle \hat{P}_e\rangle=-\gamma\langle \hat{P}_e\rangle-2\Omega\sqrt\gamma\,\mathrm{Re}\langle\hat{\sigma}_-\rangle.
\end{equation}
The mechanical interaction commutes with $\hat{P}_e$ and therefore contributes no direct population derivative. At steady state,
\begin{equation}
2\Omega\sqrt\gamma\,\mathrm{Re}\langle\hat{\sigma}_-\rangle_{\rm ss}=-\gamma\langle \hat{P}_e\rangle_{\rm ss}.
\label{eq:S_balance}
\end{equation}
Both expanding $\hat{J}_\epsilon^\dagger \hat{J}_\epsilon$ and using $\hat{\sigma}_+\hat{\sigma}_-=\hat{P}_e$ leads to
\begin{equation}
\begin{aligned}
R_\epsilon&=\epsilon^2\Omega^2+\epsilon\Omega\sqrt\gamma\langle\hat{\sigma}_++\hat{\sigma}_-\rangle_{\rm ss}+\gamma\langle \hat{P}_e\rangle_{\rm ss}\\
&=\epsilon^2\Omega^2+(1-\epsilon)\gamma\langle \hat{P}_e\rangle_{\rm ss}.
\label{eq:S_rate}
\end{aligned}
\end{equation}
Hence $R_1=\Omega^2$ regardless of $g$ and $\Delta$ for this ideal single-channel model. The population balance is also an independent test of the computed steady-state density matrix. As a side note, additional unobserved radiative channels or incoherent pump processes would modify the formula and require re-derivation.

\section{Mechanical Wigner function and negative volume}\label{S4}
The Wigner function admits the displaced-parity representation~\cite{Royer1977,CahillGlauber1969},
\begin{equation}
\begin{aligned}
&W_m(\beta)=\frac{2}{\pi}\Tr_m[\hat{\rho}_m\hat{D}(2\beta)\hat{\Pi}_m],\\
&\hat{\Pi}_m=(-1)^{\hat{b}^\dagger \hat{b}},\qquad
\hat{D}(2\beta)=e^{2\beta \hat{b}^\dagger-2\beta^*\hat{b}}.
\end{aligned}
\label{eq:S_W}
\end{equation}
With $\beta=X+iY$, where $X,Y\in\mathbb{R}$ and $d^2\beta=dX\,dY$, the phase-space normalization is $\int_{\mathbb C}d^2\beta\,W_m(\beta)=1$. In a Fock basis, one obtains $W_{\hat{\rho}}(\beta)=\sum_{n,k}\rho_{nk}W_{|n\rangle\langle k|}(\beta)$; the matrix elements are expressed in terms of associated Laguerre polynomials. Using the Fock-basis convention adopted here, the diagonal and off-diagonal parts can be evaluated as
\begin{equation}
\begin{aligned}
W_m(\beta)={}&\frac{2}{\pi}e^{-2|\beta|^2}\bigg\{
\sum_{n=0}^{N_{\rm cutoff}-1}\rho_{nn}(-1)^n L_n(4|\beta|^2)\\
+\,2\operatorname{Re}&\sum_{n>k}\rho_{nk}(-1)^k
\sqrt{\frac{k!}{n!}}(2\beta^*)^{n-k}L_k^{(n-k)}(4|\beta|^2)\bigg\}.
\end{aligned}
\end{equation}
Here, $\rho_{nk}=\langle n|\hat{\rho}_m|k\rangle$ denotes the mechanical density-matrix element in the Fock basis, while $L_n(x)$ and $L_k^{(n-k)}(x)$ are the ordinary and associated Laguerre polynomials, respectively.

The integrated negative volume is defined by $\Nm=\int d^2\beta\,\max\{-W_m(\beta),0\}$, which is distinct from $\min W_m$. In particular, for the vacuum $W_0=(2/\pi)e^{-2|\beta|^2}\ge0$, while for one phonon $W_1=(2/\pi)(4|\beta|^2-1)e^{-2|\beta|^2}$. Direct polar integration yields
\begin{equation}
\begin{aligned}
\Nm(|1\rangle)&=\frac12\left(\int|W_1(\beta)|d^2\beta-1\right)\\
&=2e^{-1/2}-1\simeq0.2130613.
\end{aligned}
\end{equation}
The numerical integral is evaluated over the square $[-5.5,5.5]^2$ in the complex-$\beta$ plane, with Simpson quadrature on each axis. Because $\max(0,-W)$ is only piecewise differentiable across a zero contour, small nonmonotonic quadrature fluctuations with grid size are expected. A real $\epsilon$ scan can be accelerated by computing the three unnormalized Wigner components of Eq.~\eqref{eq:S_blocks} only once per steady state. The linearity then generates the normalized Wigner surface for each $\epsilon$ using a quadratic numerator and the scalar $R_\epsilon$.

\section{Wigner decomposition of photodetection interference}\label{S5}
In order to clarify the underlying mechanism behind the click-conditioned mechanical Wigner negativity, we decompose the Wigner representation of Eq.~(6) of the main into the three contributions that enter the normalized conditional mechanical state. Introducing $\mathcal{W}[\hat{A}]$ denoting the Wigner transform of an operator $\hat{A}$ acting on the mechanical mode, and making use of the linearity of the Wigner transform, Eq.~\eqref{eq:S_W} implies

\begin{figure}[t]
\centering
\includegraphics[width=\columnwidth]{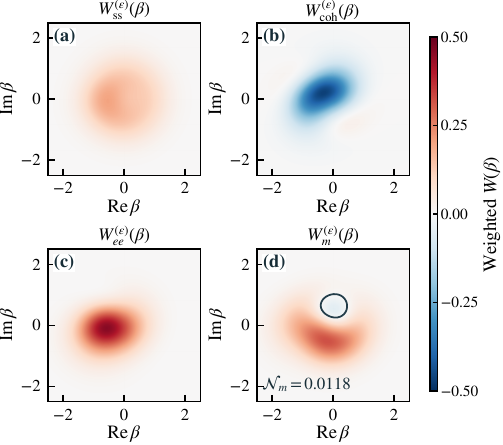}
\caption{\label{figS1}Wigner decomposition of the click-conditioned mechanical state for $g/\gamma=0.8$, $\Delta/\gamma=0.8$, $\varepsilon=0.905$, $\bar{n}_m=0$, and $\kappa_m/\gamma=0.04$. (a) Weighted unconditional-marginal contribution $W_{\mathrm{ss}}^{(\varepsilon)}(\beta)$ defined in Eq.~(\ref{eq:Wss_weighted}). (b) Weighted coherence contribution $W_{\mathrm{coh}}^{(\varepsilon)}(\beta)$ defined in Eq.~(\ref{eq:Wcoh_weighted}). (c) Weighted excited-state contribution $W_{ee}^{(\varepsilon)}(\beta)$ defined in Eq.~(\ref{eq:Wee_weighted}). (d) Full click-conditioned mechanical Wigner function $W_m^{(\varepsilon)}(\beta)$, equal to the sum of panels (a)--(c). The same phase-space window, color map, and contour convention as in Fig.~2 of the main text are used. Dark contours mark zero crossings. The negative region in panel (d) follows the negative lobe in panel (b), while panels (a) and (c) remain nonnegative on the resolved grid.}
\end{figure}

\begin{equation}
W_m^{(\varepsilon)}(\beta)
=
W_{\mathrm{ss}}^{(\varepsilon)}(\beta)
+
W_{\mathrm{coh}}^{(\varepsilon)}(\beta)
+
W_{ee}^{(\varepsilon)}(\beta),
\label{eq:Wigner_decomp_sum}
\end{equation}

with
\begin{align}
W_{\mathrm{ss}}^{(\varepsilon)}(\beta)
&=
\frac{\varepsilon^2 \Omega^2}{R_\varepsilon}\,
\mathcal{W}\!\left[\hat{\rho}_{ee}+\hat{\rho}_{gg}\right],
\label{eq:Wss_weighted}
\\
W_{\mathrm{coh}}^{(\varepsilon)}(\beta)
&=
\frac{\varepsilon \Omega \sqrt{\gamma}}{R_\varepsilon}\,
\mathcal{W}\!\left[\hat{\rho}_{eg}+\hat{\rho}_{ge}\right],
\label{eq:Wcoh_weighted}
\\
W_{ee}^{(\varepsilon)}(\beta)
&=
\frac{\gamma}{R_\varepsilon}\,
\mathcal{W}\!\left[\hat{\rho}_{ee}\right].
\label{eq:Wee_weighted}
\end{align}
Here, $R_\varepsilon>0$ is the click rate defined in Eq.~(5) of the main text, and the three terms correspond, respectively, to the unconditional mechanical marginal, the TLS--mechanics coherence contribution, and the excited-state-conditioned mechanical block. The quantity $W_{\mathrm{coh}}^{(\varepsilon)}(\beta)$ is real because $\hat{\rho}_{eg}+\hat{\rho}_{ge}$ is Hermitian, but it is not the Wigner function of a normalized quantum state.

Figure~\ref{figS1} shows these three contributions for the representative point $g/\gamma=0.8$, $\Delta/\gamma=0.8$, $\varepsilon=0.905$, $\bar{n}_m=0$, and $\kappa_m/\gamma=0.04$, corresponding to the main-text Fig.~2(c). In this scenario, $W_{\mathrm{ss}}^{(\varepsilon)}(\beta)$ and $W_{ee}^{(\varepsilon)}(\beta)$ remain nonnegative on the resolved phase-space grid, whereas $W_{\mathrm{coh}}^{(\varepsilon)}(\beta)$ develops a negative lobe. The negative region in the full click-conditioned Wigner function $W_m^{(\varepsilon)}(\beta)$ therefore tracks the coherence contribution. As a result, for this representative moderate-coupling point, the interference term proportional to $\hat{\rho}_{eg}+\hat{\rho}_{ge}$ is necessary for the appearance of the negative Wigner region.

It is worth emphasizing that, at $g/\gamma=1$, weak negativity survives even for $\varepsilon=0$, indicating that detection interference enhances rather than universally generates mechanical Wigner negativity. Its role therefore depends on the coupling regime.

\section{Polaron shift and detuning dependence}\label{S6}
The static interaction can be diagonalized by a conditional displacement. By setting $\eta=g/\omega_m$ and $\hat{U}=e^{\eta \hat{P}_e(\hat{b}^\dagger-\hat{b})}$, owing to $\hat{U} \hat{b}\hat{U}^\dagger=\hat{b}-\eta \hat{P}_e$ and $\hat{P}_e^2=\hat{P}_e$, we obtain
\begin{equation}
\hat{U}[\omega_m \hat{b}^\dagger \hat{b}+g\hat{P}_e(\hat{b}+\hat{b}^\dagger)+\Delta \hat{P}_e]\hat{U}^\dagger=\omega_m \hat{b}^\dagger \hat{b}+\left(\Delta-\frac{g^2}{\omega_m}\right)\hat{P}_e.
\label{eq:S_polaron}
\end{equation}
The drive is simultaneously dressed by the mechanical displacement operator:
\begin{equation}
\hat{U}\hat{\sigma}_\pm \hat{U}^\dagger=\hat{\sigma}_\pm e^{\pm\eta(\hat{b}^\dagger-\hat{b})}.
\end{equation}
The effective static resonance is thus located near $\Delta_{\rm pol}=\Delta-g^2/\omega_m=0$, although the exact extrema also reflect dissipative broadening, drive saturation, phonon sidebands, and measurement interference. For $g/\gamma=0.8$ and $\omega_m/\gamma=1$, $g^2/\omega_m=0.64\gamma$, consistent with the improved example $\Delta/\gamma=0.60$. For $g/\gamma=1$, the shift equals $\gamma$, close to the improved $\Delta/\gamma=1.05$. These comparisons provide a physical interpretation, not an analytic formula for the full nonlinear optimization. Transforming the original local master equation exactly is a change of representation; deriving a different microscopic dressed-bath master equation entails a distinct approximation and is not claimed here.

\section{Numerical methods and Fock-space and phase-space-grid convergence}\label{S7}
After truncating to $N_{\rm cutoff}$ mechanical Fock states, the total dimension becomes $2N_{\rm cutoff}$. With column-vectorization, the Liouvillian is represented by
\begin{equation}
\begin{aligned}
\mathbb L={}&-i(\hat{I}\otimes \hat{H}-\hat{H}^T\otimes \hat{I})\\
&+\sum_j\Big[\hat{c}_j^*\otimes \hat{c}_j
-\tfrac12 \hat{I}\otimes(\hat{c}_j^\dagger \hat{c}_j)
-\tfrac12(\hat{c}_j^\dagger \hat{c}_j)^T\otimes \hat{I}\Big].
\end{aligned}
\end{equation}
Here, $\operatorname{vec}$ denotes column-wise vectorization. Both superscripts $T$ and $*$ denote matrix transposition and elementwise
complex conjugation, respectively. The operator $\hat{I}$ is the identity on the truncated joint Hilbert space.

\begin{figure}[t]
\centering\includegraphics[width=\columnwidth]{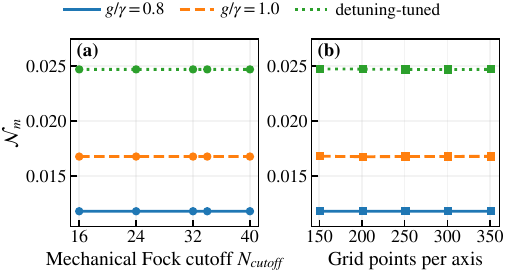}
\caption{\label{figS2}Numerical convergence for the two fixed-detuning measurement choices and the detuning-tuned point. The three parameter sets $(g/\gamma,\Delta/\gamma,\varepsilon)$ are $(0.8,0.8,0.905)$, $(1,0.8,1)$, and $(1,1.05,0.96)$. (a) Mechanical Fock cutoff convergence using a $251\times251$ Wigner integration grid. (b) Wigner integration grid convergence at fixed mechanical Fock cutoff $N_{\rm cutoff}=34$. The integration domain is $[-5.5,5.5]^2$ in mechanical phase space.}
\end{figure}

The steady state can be obtained from the sparse linear system with one row replaced by $\Tr(\hat{\rho})=1$. The reconstructed density matrix is symmetrized and checked for trace, Hermiticity, and positivity. For representative cases the residual $\|\mathbb L\operatorname{vec}(\hat{\rho}_{\rm ss})\|_2$ is at the numerical linear-solve precision. Numerical scripts also verify the identity $R_1=\Omega^2$, the single-phonon analytic negative volume, and agreement between joint clicked-state partial tracing and Eq.~\eqref{eq:S_blocks}. The convergence of the mechanical Fock cutoff and the Wigner integration grid is documented in Table~\ref{tabSI} and Fig.~\ref{figS2}, respectively.

\begin{table*}[t]
\caption{\label{tabSI}Mechanical cutoff convergence with a $251\times251$ Wigner grid on $[-5.5,5.5]^2$. Columns give $\Nm$ for $(g/\gamma,\Delta/\gamma,\epsilon)=(0.8,0.8,0.905)$, $(1,0.8,1)$ and $(1,1.05,0.96)$.}
\begin{ruledtabular}\begin{tabular}{cccc}
$N_{\rm cutoff}$ & $(0.8,0.8,0.905)$ & $(1,0.8,1)$ & $(1,1.05,0.96)$\\\hline
16 & 0.01179230 & 0.01676977 & 0.02470935\\
24 & 0.01179214 & 0.01677193 & 0.02470967\\
32 & 0.01179214 & 0.01677189 & 0.02470965\\
34 & 0.01179214 & 0.01677189 & 0.02470965\\
40 & 0.01179214 & 0.01677189 & 0.02470965
\end{tabular}\end{ruledtabular}
\end{table*}
At $N_{\rm cutoff}=34$, varying the Wigner-grid resolution from $151$ to $351$ points per axis changes the calculated negative volumes by only a few $10^{-5}$ across the three cases. We therefore quote approximately four decimal places in the Letter. In addition, we verify Fock-cutoff convergence for the two complex-displacement optima shown in Fig.~4 of the main text, utilizing a $251\times251$ Wigner grid over $[-5.5,5.5]^2$. For $(g/\gamma,z)=(0.8,0.918-0.087i)$ and $(1,0.679+0.477i)$ at $\Delta/\gamma=0.8$, increasing $N_{\rm cutoff}$ from $24$ to $36$ changes
$\mathcal{N}_m$ by less than $4\times10^{-8}$ and $R_\alpha/\gamma$ by at most approximately $1.3\times10^{-7}$. The converged values are $\mathcal{N}_m=0.011984337$ and $0.029166948$, with $R_\alpha/\gamma=0.111429931$ and $0.126590857$, respectively, confirming convergence at the precision in our work.

\section{Additional click rates, detuning-tuned Wigner distributions, and conditional relaxation}\label{S8}

\begin{figure}[t]
\centering\includegraphics[width=\columnwidth]{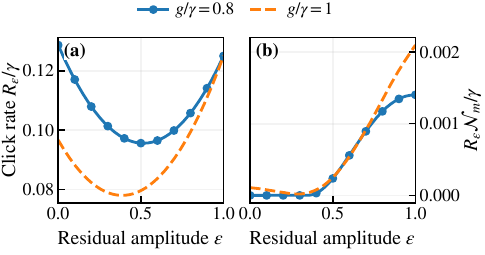}
\caption{\label{figS3}Single-click probability rate (a) and rate-weighted negativity (b) for $g/\gamma=0.8$ and $1.0$ at $\Delta/\gamma=0.8$, using the same steady state for each complete $\epsilon$ scan.}
\end{figure}

\begin{figure}[t]
\centering\includegraphics[width=\columnwidth]{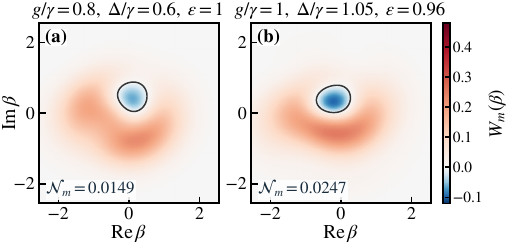}
\caption{\label{figS4}Additional click-conditioned mechanical Wigner distributions for the improved, detuning-adjusted representatives, both with $g/\gamma\le1$. Negative regions are enclosed by the zero contour. The right panel uses $\epsilon=0.96$, rather than the direct-counting value $\epsilon=1$ employed in Fig.~3(c) of the main text.}
\end{figure}

Changing the detector's coherent displacement affects the conditional density matrix and the probability density $R_\epsilon$. For the fixed $\Delta/\gamma=0.8$ benchmarks, $R_\epsilon/\gamma$ evaluates to approximately $0.12867$ at $(g/\gamma,\epsilon)=(0.8,0)$, $0.11460$ at $(g/\gamma,\epsilon)=(0.8,0.905)$, $0.09664$ at $(g/\gamma,\epsilon)=(1,0)$, and $0.12500$ at $(g/\gamma,\epsilon)=(1,1)$. The detuning-adjusted case $(g/\gamma,\Delta/\gamma,\epsilon)=(1,1.05,0.96)$ gives $R_\epsilon/\gamma\simeq0.11931$. Figure~\ref{figS3} shows both $R_\epsilon$ and $R_\epsilon\Nm$. The detuning-tuned examples in Fig.~\ref{figS4} preserve the mechanical negativity at lower $g$ without invoking a coupling beyond $g/\gamma=1$. At $g/\gamma=0.8$, $\Delta/\gamma=0.60$, and $\epsilon=1$, we achieve the negative volume $\Nm\simeq0.01490$. At $g/\gamma=1$, $\Delta/\gamma=1.05$, and $\epsilon=0.96$, the negative volume is $\Nm\simeq0.02471$. A full optimization over drive, bath, complex displacement, and detuning has not been carried out.

\begin{figure}[t]
\centering\includegraphics[width=\columnwidth]{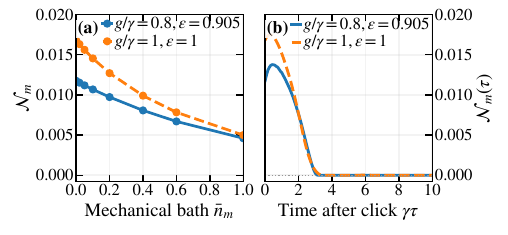}
\caption{\label{figM4}Thermal sensitivity and post-click evolution of heralded mechanical Wigner negativity at $\Delta/\gamma=0.8$ and $\kappa_m/\gamma=0.04$ for $(g/\gamma,\varepsilon)=(0.8,0.905)$ and $(1,1)$. (a) Negative volume $\Nm$ versus the mean mechanical bath occupation $\bar n_m$, with the joint steady state recalculated at each value. (b) Subsequent evolution after a single heralding click at $\bar n_m=0$, where $\tau=0$ denotes the instant immediately after the detected click. The coherent drive remains on, and the clicked joint state evolves under the unconditional Liouvillian, without postselection on subsequent detection records.}
\end{figure}

For thermal robustness, the bath occupation is varied while all other parameters are kept fixed. The corresponding negative-volume and post-click traces are shown in Fig.~\ref{figM4}. Specifically, Figure~\ref{figM4}(a) shows the sensitivity of the heralded mechanical Wigner negativity to the mean thermal occupation $\bar n_m$ of the mechanical bath. At $\bar n_m=1$, for example, the negative volume in the baseline choices decreases to approximately $0.00460$ for $(g/\gamma,\epsilon)=(0.8,0.905)$ and $0.00498$ for $(g/\gamma,\epsilon)=(1,1)$. This persistence indicates limited tolerance to thermal noise, although the negativity is substantially reduced from its zero-temperature value.
For reference, the zero-temperature ($\bar{n}_m=0$)
click rates for these two parameter choices are
$R_\varepsilon/\gamma\simeq 0.11460$ and $0.12500$,
respectively, as listed in Table~I of the main text.
At $\bar{n}_m=1$, the corresponding
rates are approximately $0.11292$ and $0.12500$.
Both rates remain of order $0.1\gamma$, comparable
to the incident photon flux $\Omega^2=0.125\gamma$.
In the ideal single-port model, the identity
$R_1=\Omega^2$ holds independently of the mechanical
bath occupation, whereas $R_\varepsilon$ for
$\varepsilon\neq 1$ generally depends on $\bar{n}_m$
through the steady-state excited-state population.
Consequently, the thermal suppression of Wigner negativity
under direct output counting reflects degradation
of the conditional mechanical state rather than
a reduction in the click rate.

For the case of post-click relaxation, the joint clicked state evolves without further conditioning as
\begin{equation}
\hat{\rho}_{am}^{(\epsilon)}(\tau)=e^{\mathcal L\tau}\hat{\rho}_{am}^{(\epsilon)}(0),\qquad
\hat{\rho}_m^{(\epsilon)}(\tau)=\Tr_a\hat{\rho}_{am}^{(\epsilon)}(\tau).
\end{equation}
Here, $\tau$ denotes the time elapsed after the heralding click, and $\hat{\rho}_{am}^{(\epsilon)}(0)$ is the normalized post-click joint state defined in Eq.~\eqref{eq:S_cond}. Its time-dependent Wigner function and negative volume are recomputed from $\hat{\rho}_m^{(\epsilon)}(\tau)$. The time curves in Fig.~\ref{figM4}(b) are calculated using $N_{\rm cutoff}=24$ and a coarser Wigner grid than the steady-state benchmark, sufficient to resolve the finite lifetime but not intended to quote high-precision temporal extrema. As can be seen from Fig.~\ref{figM4}(b), after a small initial transient increase, the negativity rapidly vanishes on a timescale of a few inverse TLS linewidths. This timescale is much shorter than the bare mechanical energy-relaxation time $\kappa_m^{-1}=25/\gamma$, indicating that the loss of Wigner negativity reflects the full driven TLS-mechanics dynamics rather than mechanical damping alone.

\section{Phase-sensitive photodetection: Negativity criterion and optimization}\label{S9}
\subsection{Complex-displacement formalism}\label{S9A}
The real-displacement analysis of the Letter takes the residual detector amplitude to be $\alpha=\varepsilon\Omega$, with $0\leq\varepsilon\leq1$. To account for the additional phase-sensitive control discussed in the main text, we extend the photon-counting operator to an arbitrary complex detector amplitude,
\begin{equation}
\hat{J}_\alpha=\alpha \hat{I}+\sqrt{\gamma}\,\hat{\sigma}_-, \qquad \alpha\in\mathbb C.
\label{eq:SM_complex_jump}
\end{equation}
The corresponding output-field displacement is $\alpha-\Omega$.
This modifies the counting instrument but leaves the unconditional
TLS-mechanics Liouvillian unchanged. For the steady-state TLS blocks
$\hat{\rho}_{ij}$ defined in Sec.~\ref{S2}, the normalized clicked mechanical
state becomes
\begin{equation}
\hat{\rho}_m^{(\alpha)}
=\frac{|\alpha|^2(\hat{\rho}_{ee}+\hat{\rho}_{gg})
+\sqrt{\gamma}\left(\alpha^*\hat{\rho}_{eg}
+\alpha\hat{\rho}_{ge}\right)+\gamma\hat{\rho}_{ee}}{R_\alpha},
\label{eq:SM_complex_state}
\end{equation}
where $R_\alpha$ is the exact ideal single-port click rate, with the form
\begin{equation}
R_\alpha
=|\alpha|^2+\gamma \langle\hat{P}_e\rangle_{\rm ss}
+2\sqrt{\gamma}\,
\mathrm{Re}\!\left[\alpha^*
\langle\hat{\sigma}_-\rangle_{\rm ss}\right].
\label{eq:SM_complex_rate}
\end{equation}
Note that $\langle\hat{P}_e\rangle_{\rm ss}=\operatorname{Tr}_{am}(\hat{P}_e \hat{\rho}_{am}^{\rm ss})=\Tr_m(\hat{\rho}_{ee})$ with $\hat{\rho}_{ee}=\langle e|\hat{\rho}_{am}^{\rm ss}|e\rangle$ and $\langle\hat{\sigma}_-\rangle_{\rm ss}=\operatorname{Tr}_{am}(\hat{\sigma}_- \hat{\rho}_{am}^{\rm ss})=\Tr_m(\hat{\rho}_{eg})$ with $\hat{\rho}_{eg}=\langle e|\hat{\rho}_{am}^{\rm ss}|g\rangle$. For $\alpha=\varepsilon\Omega\in\mathbb{R}$, Eqs.~\eqref{eq:SM_complex_state} and \eqref{eq:SM_complex_rate} reduce respectively
to Eqs.~\eqref{eq:NS_blocks} [with its numerator given by Eq.~\eqref{eq:S_blocks}] and \eqref{eq:S_rate}, while arbitrary complex $\alpha$ also
probes the phase of the steady-state optical coherence.
In particular, writing $\alpha=x+iy$, the interference
block in Eq.~\eqref{eq:SM_complex_state} exhibits
$\sqrt{\gamma}\{x(\hat{\rho}_{eg}+\hat{\rho}_{ge})
+iy(\hat{\rho}_{ge}-\hat{\rho}_{eg})\}$.
The real-displacement scan therefore controls only
the contribution of the Hermitian coherence quadrature
$\hat{\rho}_{eg}+\hat{\rho}_{ge}$, whereas a nonzero imaginary
part of $\alpha$ additionally accesses the complementary
quadrature $i(\hat{\rho}_{ge}-\hat{\rho}_{eg})$.
The two Hermitian blocks need not have identical
Wigner structures. The negativity is therefore
not generally even under $y\to-y$.
By tuning their relative contributions, complex
displacement can strengthen the negative interference
in selected regions of mechanical phase space,
thereby enhancing the integrated negative volume.
This provides an additional phase-sensitive control
of the existing TLS-mechanics coherence beyond
varying the real displacement amplitude alone.
The enhancement is parameter dependent, since the
coherent background and the normalization also change
with $\alpha$. In particular, the click rate must be evaluated
from Eq.~\eqref{eq:SM_complex_rate}, as it generally depends on both
the amplitude and phase of the complex displacement.

\subsection{Wigner negativity criterion}\label{S9B}
Further, we define that $W_{\rm ss}(\beta)$, $W_{ee}(\beta)$, and $W_{eg}(\beta)$ denote the Wigner transforms of
$\hat{\rho}_{ee}+\hat{\rho}_{gg}$, $\hat{\rho}_{ee}$, and $\hat{\rho}_{eg}$, respectively.
The normalized conditional Wigner function then reads
\begin{equation}
W_m^{(\alpha)}(\beta)=\frac{\widetilde W_m^{(\alpha)}(\beta)}{R_\alpha},
\label{eq:SM_phase_wigner_norm}
\end{equation}
with
\begin{equation}
\widetilde W_m^{(\alpha)}(\beta)
=|\alpha|^2W_{\rm ss}(\beta)
+2\sqrt{\gamma}\,\mathrm{Re}\!\left[\alpha^\ast W_{eg}(\beta)\right]
+\gamma W_{ee}(\beta).
\label{eq:SM_phase_wigner}
\end{equation}
Because $R_\alpha>0$ whenever the click-conditioned state is well defined,
$W_m^{(\alpha)}(\beta)$ and $\widetilde W_m^{(\alpha)}(\beta)$ have the same sign.
Consequently, the existence of a negative normalized Wigner value at a fixed phase-space point $\beta$
is equivalent to the existence of $\alpha$ such that $\widetilde W_m^{(\alpha)}(\beta)<0$.

For $W_{\rm ss}(\beta)>0$, Eq.~\eqref{eq:SM_phase_wigner} can be written as
\begin{equation}
\begin{aligned}
\widetilde W_m^{(\alpha)}(\beta)
={}&W_{\rm ss}(\beta)\left|\alpha+\sqrt{\gamma}\frac{W_{eg}(\beta)}{W_{\rm ss}(\beta)}\right|^2\\
&+\gamma\left[W_{ee}(\beta)-\frac{|W_{eg}(\beta)|^2}{W_{\rm ss}(\beta)}\right].
\label{eq:SM_square}
\end{aligned}
\end{equation}
Hence the numerator is minimized at
\begin{equation}
\alpha_{\rm min}(\beta)
=-\sqrt{\gamma}\,\frac{W_{eg}(\beta)}{W_{\rm ss}(\beta)},
\label{eq:SM_alpha_min_num}
\end{equation}
with minimum
\begin{equation}
\min_{\alpha\in\mathbb C}\widetilde W_m^{(\alpha)}(\beta)
=\gamma\left[W_{ee}(\beta)-\frac{|W_{eg}(\beta)|^2}{W_{\rm ss}(\beta)}\right].
\label{eq:SM_Wmin_num}
\end{equation}
Therefore a negative normalized Wigner value is achieved at the phase-space point $\beta$ if and only if
\begin{equation}
|W_{eg}(\beta)|^2>W_{\rm ss}(\beta)W_{ee}(\beta).
\label{eq:SM_criterion}
\end{equation}
This criterion concerns the sign of the normalized Wigner function at a single phase-space point.
By contrast, the integrated negative volume $\mathcal N_m$ is a global quantity obtained by integrating the negative part of the fully normalized Wigner distribution over $\beta$.

The exact minimization of the normalized quantity $W_m^{(\alpha)}(\beta)$ can be obtained from the generalized Rayleigh quotient~\cite{Longsine1980}
\begin{equation}
W_m^{(\alpha)}(\beta)=
\frac{\mathbf u^\dagger \mathbf M_W(\beta)\mathbf u}
{\mathbf u^\dagger \mathbf M_R\mathbf u},
\qquad
\mathbf u=
\begin{pmatrix}
\alpha\\[2pt] 1
\end{pmatrix},
\label{eq:SM_rayleigh}
\end{equation}
with
\begin{equation}
\begin{aligned}
\mathbf M_W(\beta)=&
\begin{pmatrix}
W_{\rm ss}(\beta) & \sqrt{\gamma}\,W_{eg}(\beta)\\
\sqrt{\gamma}\,W_{eg}^\ast(\beta) & \gamma W_{ee}(\beta)
\end{pmatrix},\\
\mathbf M_R=&
\begin{pmatrix}
1 & \sqrt{\gamma}\,c_{eg}\\
\sqrt{\gamma}\,c_{eg}^\ast & \gamma p_e
\end{pmatrix}.
\label{eq:SM_matrices}
\end{aligned}
\end{equation}
Here, $c_{eg}=\Tr_m(\hat{\rho}_{eg})$ and $p_e=\Tr_m(\hat{\rho}_{ee})$ indicate the steady-state TLS coherence and excited-state population, respectively. The optimization of $W_m^{(\alpha)}(\beta)$ is
restricted to detector amplitudes satisfying
$R_\alpha=\mathbf{u}^\dagger \mathbf M_R\mathbf{u}>0$.
When $\mathbf M_R$ is positive definite, the infimum over
complex $\alpha$ is given by the smallest generalized
eigenvalue of
$\mathbf M_W(\beta)\mathbf{u}=\lambda \mathbf M_R\mathbf{u}$,
where the limiting direction
$|\alpha|\rightarrow\infty$ is also included.
If $\mathbf M_R$ is singular, the optimization must be
restricted to the nonzero-rate support.
For the purpose of determining whether a negative
normalized Wigner value can exist at a fixed
phase-space point with $W_{\mathrm{ss}}(\beta)>0$,
Eq.~\eqref{eq:SM_criterion} clearly provides the necessary and
sufficient condition, because the normalization by
$R_\alpha>0$ does not change the sign.

For comparison, if $\alpha=x$ is restricted to be real, minimizing the numerator of Eq.~\eqref{eq:SM_phase_wigner} gives
\begin{equation}
\begin{aligned}
&\min_{x\in\mathbb R}\widetilde W_m^{(x)}(\beta)
=\gamma\left[W_{ee}(\beta)-\frac{[\operatorname{Re}W_{eg}(\beta)]^2}{W_{\rm ss}(\beta)}\right],\\
&\min_{x\in\mathbb R}\widetilde W_m^{(x)}
-\min_{\alpha\in\mathbb C}\widetilde W_m^{(\alpha)}
=\gamma\frac{[\operatorname{Im}W_{eg}(\beta)]^2}{W_{\rm ss}(\beta)}\ge0.
\label{eq:SM_real_complex_gap}
\end{aligned}
\end{equation}
This nonnegative difference quantifies the extra phase-sensitive cancellation that becomes available when the detector displacement acquires an imaginary part.

For the two complex-displacement optima plotted in Figs.~4(a) and 4(b) of the main text
and Figs.~\ref{figS5}(a) and \ref{figS5}(b), evaluating
$\Xi(\beta)\equiv |W_{eg}(\beta)|^2-W_{\rm ss}(\beta)W_{ee}(\beta)$ and $W_{\rm ss}(\beta)$
at the phase-space minimum of the fully normalized Wigner function gives (i)
$\Xi(\beta_{\min})\simeq 0.00109$ and $W_{\rm ss}(\beta_{\min})\simeq 0.1634$ for $g/\gamma=0.8$, and (ii)
$\Xi(\beta_{\min})\simeq 0.00173$ and $W_{\rm ss}(\beta_{\min})\simeq 0.1091$ for $g/\gamma=1$,
which well confirms consistency with the
pointwise negativity criterion, cf. Eq.~\eqref{eq:SM_criterion}.

Before ending, two additional aspects are worth noting:

First, the condition $W_{\mathrm{ss}}(\beta)>0$ is not guaranteed for an arbitrary mechanical state and is required only for the completed-square form of the criterion. More generally, the existence of a negative normalized Wigner value for some complex detector amplitude is equivalent to the Hermitian matrix $\mathbf M_W(\beta)$ having a negative eigenvalue $\lambda$, without the need for imposing $W_{\mathrm{ss}}(\beta)>0$.

Second, for $W_{\rm ss}(\beta)>0$, restricting $\alpha$ to the entire
real axis yields the stricter pointwise negativity criterion
$[\operatorname{Re}W_{eg}(\beta)]^2>
W_{\rm ss}(\beta)W_{ee}(\beta)$ because of $|W_{eg}(\beta)|^2=[\operatorname{Re}W_{eg}(\beta)]^2 + [\operatorname{Im}W_{eg}(\beta)]^2$.
Consequently, complex phase control can generate local Wigner
negativity even when this real-amplitude condition fails, by
accessing the imaginary quadrature of the TLS-mechanics
coherence.

\subsection{Numerical scan protocol}\label{S9C}
\begin{figure}[t]
\centering
\includegraphics[width=\columnwidth]{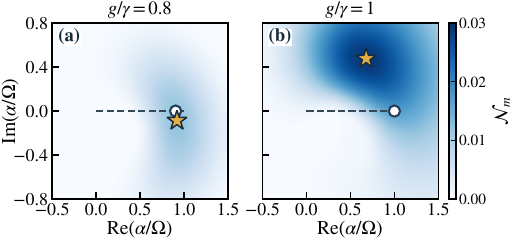}
\caption{\label{figS5}Integrated mechanical Wigner negative volume $\Nm$ as a function of the normalized residual coherent amplitude $z=\alpha/\Omega$ at the detector, at fixed detuning $\Delta/\gamma=0.8$: (a) $g/\gamma=0.8$ and (b) $g/\gamma=1$. The corresponding applied output-field displacement is
$\alpha-\Omega=(z-1)\Omega$. The dashed segment indicates the original real interval $0\leq\varepsilon\leq1$; open circles mark its optimum,
and stars mark the numerical optima in the displayed complex region. The common parameters and plotting window are given in Sec.~\ref{S9C}.}
\end{figure}

\begin{figure}[t]
\centering
\includegraphics[width=\columnwidth]{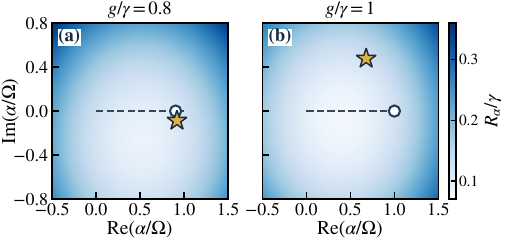}
\caption{\label{figS6}Ideal single-click rate $R_\alpha/\gamma$ versus the normalized residual coherent amplitude $z=\alpha/\Omega$ for the two fixed-detuning cases of Fig.~\ref{figS5}. Panels and markers follow the same conventions as Fig.~\ref{figS5}. The stars indicate the displacement settings that maximize the mechanical Wigner negative volume, rather than the click rate.}
\end{figure}

\begin{figure}[t]
\centering
\includegraphics[width=\columnwidth]{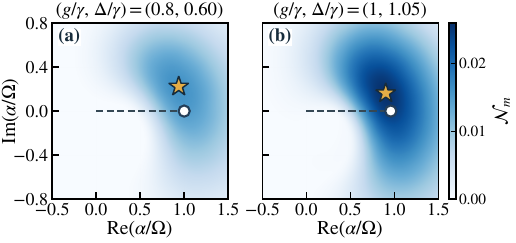}
\caption{\label{figS7}Integrated mechanical Wigner negative volume $\Nm$ as a function of the normalized residual coherent amplitude $z=\alpha/\Omega$ at the detector for the detuning-tuned points: (a) $(g/\gamma,\Delta/\gamma)=(0.8,0.60)$ and (b) $(g/\gamma,\Delta/\gamma)=(1,1.05)$. The corresponding applied output-field displacement is $(z-1)\Omega$. The dashed real segment, open circles, and stars have the same meaning as in Fig.~\ref{figS5}.}
\end{figure}

\begin{figure}[t]
\centering
\includegraphics[width=\columnwidth]{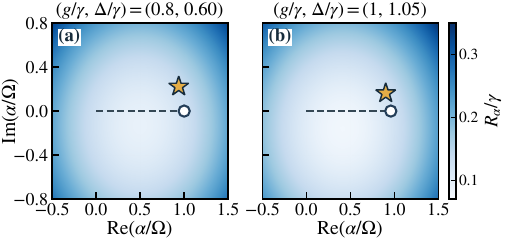}
\caption{\label{figS8}Ideal click-rate landscape $R_\alpha/\gamma$ as a function of the normalized residual coherent amplitude $z=\alpha/\Omega$ for the two detuning-tuned cases of Fig.~\ref{figS7}. The same complex-plane window, panel assignment, and marker convention are used. The stars identify the displacement settings that maximize the mechanical Wigner negative volume, not the click rate.}
\end{figure}

We solve the same steady-state Lindblad equation as in Sec.~\ref{S1},
with $\Omega^2/\gamma=1/8$, $\omega_m/\gamma=1$,
$\kappa_m/\gamma=0.04$, and $\bar n_m=0$. For the sake of simplicity, we introduce the normalized complex detector
amplitude $z=\alpha/\Omega$ and denote by
$z_\ast$ the value that maximizes the
integrated mechanical Wigner negative volume
$\mathcal{N}_m$ within the specified scan region.
Figures~\ref{figS5}-\ref{figS8} cover
$-0.5\leq\mathrm{Re}\,z\leq1.5$ and
$-0.8\leq\mathrm{Im}\,z\leq0.8$.
The original real scan is the segment $z=\varepsilon\in[0,1]$.
The two-dimensional color maps use $N_{\rm cutoff}=24$ oscillator Fock states
and a $151\times151$ Wigner integration grid over
$[-5.5,5.5]^2$; quoted optima are independently evaluated
on a $251\times251$ Simpson grid.
The stars show the best points found numerically in the displayed
complex region, while the open circles denote optima on the
original real segment.

\subsection{Fixed-detuning benchmarks}\label{S9D}
For the case of $\Delta/\gamma=0.8$, the negative-volume and click-rate
landscapes are displayed in Figs.~\ref{figS5} and \ref{figS6}.
At $g/\gamma=0.8$, optimizing the complex displacement presents
$z_\ast\simeq 0.918-0.087\,i$ and
$\mathcal{N}_m\simeq 0.01198$,
compared with $\mathcal{N}_m\simeq 0.01179$
at $\varepsilon\simeq 0.905$.
The gain is only 1.6\%, and the click rate
changes from $R_\varepsilon/\gamma\simeq 0.11460$
to $R_\alpha/\gamma\simeq 0.11143$.
Accordingly, the original real scan captures nearly all
of the available negativity gain at this parameter point.

For the case of $g/\gamma=1$, a stronger phase dependence appears:
$z_\ast\simeq 0.679+0.477\,i$ gives
$\mathcal{N}_m\simeq 0.02917$
and $R_\alpha/\gamma\simeq 0.12659$.
The optimum on the original real segment is $\varepsilon=1$,
with $\mathcal{N}_m\simeq 0.01677$
and $R_1/\gamma=0.12500$.
The complex scan therefore increases the negative volume by
approximately $73.9\%$ without lowering the
click rate. Extending only the real interval to
$-0.5\leq\varepsilon\leq1.5$ produces a much smaller change:
its optimum lies near $\varepsilon\simeq 1.05$
with $\mathcal{N}_m\simeq 0.01689$.
This suggests that the pronounced enhancement arises from phase-sensitive
detection interference, not simply from allowing larger real
amplitudes.

\subsection{Detuning-tuned benchmarks}\label{S9E}
We next repeat the complex scan at the detuning-adjusted points
used for Fig.~\ref{figS4}. Figures~\ref{figS7} and \ref{figS8} give their negative-volume
and click-rate landscapes. At
$(g/\gamma,\Delta/\gamma)=(0.8,0.60)$,
$z_\ast\simeq 0.938+0.224\,i$ yields
$\mathcal{N}_m\simeq 0.01624$ and
$R_\alpha/\gamma\simeq 0.13106$.
Compared with the restricted-real optimum $\varepsilon=1$,
the negative volume increases by 9.0\%, while the
click rate increases from $0.12500\gamma$ to
approximately $0.13106\gamma$.
At $(g/\gamma,\Delta/\gamma)=(1,1.05)$,
$z_\ast\simeq 0.901+0.163\,i$
gives $\mathcal{N}_m\simeq 0.02582$
and $R_\alpha/\gamma\simeq 0.12132$,
versus $\mathcal{N}_m\simeq 0.02471$
for the real optimum $\varepsilon\simeq 0.960$.
Here the complex-phase gain is about $4.5\%$.

\begin{table*}[t]
\caption{\label{tabSII}Comparison of the restricted-real and complex-displacement optima for selected fixed and detuning-tuned points. Each row uses $\Omega^2/\gamma=1/8$, $\omega_m/\gamma=1$, $\kappa_m/\gamma=0.04$, and $\bar n_m=0$. Here $z=\alpha/\Omega$ denotes the normalized residual coherent amplitude, and $z_\ast$ denotes the value maximizing $\mathcal{N}_m$ within the scan specified in the last column. $R$ is the ideal click rate; the reported optima are obtained within the specified parameter ranges. The given click rates are evaluated using the unrounded optimized displacement parameters.}
\label{tab:SM_complex_opt}
\begin{ruledtabular}
\begin{tabular}{cccccc}
$g/\gamma$ & $\Delta/\gamma$ & $z_\ast$ &
$\mathcal{N}_m$ & $R/\gamma$ & Scan \\
$0.8$ & $0.80$ & $\varepsilon=0.905$ & $0.01179$ & $0.11460$ & $\varepsilon\in[0,1]$ \\
$0.8$ & $0.80$ & $0.918-0.087\,i$ & $0.01198$ & $0.11143$ & $\alpha\in\mathbb C$ \\
$1$ & $0.80$ & $\varepsilon=1.000$ & $0.01677$ & $0.12500$ & $\varepsilon\in[0,1]$ \\
$1$ & $0.80$ & $0.679+0.477\,i$ & $0.02917$ & $0.12659$ & $\alpha\in\mathbb C$ \\
$0.8$ & $0.60$ & $\varepsilon=1.000$ & $0.01490$ & $0.12500$ & $\varepsilon\in[0,1]$ \\
$0.8$ & $0.60$ & $0.938+0.224\,i$ & $0.01624$ & $0.13106$ & $\alpha\in\mathbb C$ \\
$1$ & $1.05$ & $\varepsilon=0.960$ & $0.02471$ & $0.11931$ & $\varepsilon\in[0,1]$ \\
$1$ & $1.05$ & $0.901+0.163\,i$ & $0.02582$ & $0.12132$ & $\alpha\in\mathbb C$ \\
\end{tabular}
\end{ruledtabular}
\end{table*}

The representative results are summarized in Table~\ref{tabSII}. These comparisons demonstrate that the enhancement from complex detector displacement depends on both coupling and detuning. At $g/\gamma=1$, complex optimization at fixed $\Delta/\gamma=0.8$ yields $\mathcal{N}_m\simeq0.02917$, exceeding the value $\mathcal{N}_m\simeq0.02582$ obtained at the detuning-tuned point $\Delta/\gamma=1.05$. Thus, the detuning that enhances negativity under real-amplitude photodetection need not be optimal when the detector phase is also adjustable. This behavior highlights the interplay between measurement-based interference and TLS-mechanics dynamics, beyond a simple compensation of the static polaron shift. The reported optima are restricted to the specified parameter sets and displacement-search regions. A global joint optimization over drive, detuning, mechanical bath parameters, and complex detector amplitude is beyond the scope of this work.

\section{Experimental feasibility and robustness}\label{S10}
\subsection{Coupling targets and implementation pathway}\label{S10A}

The benchmark parameters in the Letter, $\omega_m/\gamma=1$ and $g/\gamma=0.8$--$1$, correspond to a longitudinal coupling $g/\omega_m=0.8$--$1$. This requires an excited-state-dependent mechanical displacement of order the oscillator's zero-point scale, rather than merely a radiative linewidth smaller than $g$. A candidate architecture is a flux-sensitive superconducting qubit integrated with a mechanically compliant superconducting loop. Mechanical displacement changes the enclosed flux $\Phi(x)$ and hence the bare qubit transition frequency $\omega_{\mathrm{TLS}}[\Phi(x)]$. Expanding the transition frequency about the equilibrium position gives the longitudinal coupling
\begin{equation}
g=x_{\mathrm{zpf}}
\left|
\frac{\partial\omega_{\mathrm{TLS}}}{\partial\Phi}
\frac{\partial\Phi}{\partial x}
\right|_{x=0},
\quad
x_{\mathrm{zpf}}=
\sqrt{\frac{\hbar}{2m_{\mathrm{eff}}\omega_m}}.
\end{equation}
Here, $m_{\mathrm{eff}}$ is the effective mechanical mass, $x_{\mathrm{zpf}}$ the zero-point displacement amplitude, and $g$ an angular-frequency coupling strength. This relation provides three design handles: qubit flux responsivity, displacement-to-flux transduction, and mechanical zero-point motion. Because the coupling arises from a transition-frequency shift, $\omega_{\mathrm{TLS}}$ need not be resonant with $\omega_m$, allowing the qubit frequency to remain in a microwave band suitable for waveguide emission while the mechanical mode is engineered independently.

Flux-mediated microwave electromechanics has been demonstrated~\cite{Rodrigues2019}, and flux-controlled longitudinal and transverse interactions in a fluxonium-mechanics circuit have been investigated theoretically~\cite{Nongthombam2026}. The circuit operating point is important: a flux sweet spot suppresses the first-order longitudinal slope, whereas increased slope can enhance flux-noise sensitivity. The projected qubit-mechanics Hamiltonian must also be characterized for transverse admixture and leakage outside the qubit subspace. Spectroscopic extraction of the longitudinal coupling and its flux dependence would therefore be a natural first experimental milestone.

Existing devices establish several complementary capabilities, while quantifying the coupling still to be gained. A quantum dot-phononic-resonator system has reached $g_{\mathrm{ep}}/\omega_m\simeq0.002$~\cite{Spinnler2024}. A fluxonium-phonon device has achieved a coupling rate of approximately $2\pi\times14\,\mathrm{MHz}$ with $\omega_m/2\pi=690\,\mathrm{MHz}$, corresponding to a normalized dispersive coupling of about $0.02$~\cite{Lee2023}. Strong intrinsic longitudinal coupling has separately been demonstrated between a superconducting qubit and a microwave resonator~\cite{Potts2025}. The latter demonstrations do not yet realize the longitudinal mechanical coupling required here, but show how qubit coherence, mechanical control, and longitudinal circuit interactions can be developed as distinct experimental building blocks.

A route for increasing $g/\omega_m$ is to enhance the flux-conversion factor or reduce the mechanical frequency and effective mass. At fixed $m_{\mathrm{eff}}$ and flux responsivity, $x_{\mathrm{zpf}}\propto\omega_m^{-1/2}$ and hence $g/\omega_m\propto\omega_m^{-3/2}$. For instance, at $\omega_m/2\pi=100\,\mathrm{MHz}$, the target $g/\omega_m=0.8$--$1$ requires $g/2\pi=80$--$100\,\mathrm{MHz}$, providing a quantitative device-design target. Mechanical-frequency engineering, including electrostatic softening~\cite{Rips2012}, could help access larger normalized couplings. It also increases thermal occupation, however, according to
\begin{equation}
\bar n_m=
\left[
\exp\left(\frac{\hbar\omega_m}{k_B T}\right)-1
\right]^{-1},
\end{equation}
where $k_B$ is Boltzmann's constant and $T$ is the mechanical bath temperature. At $T=20\,\mathrm{mK}$, $\bar n_m\simeq0.10$ for $\omega_m/2\pi=1\,\mathrm{GHz}$ but $\bar n_m\simeq3.69$ for $100\,\mathrm{MHz}$. Cooling and suppression of excess heating must therefore be co-designed with coupling enhancement. Mechanical ground-state preparation and tomography in superconducting quantum-acoustic devices~\cite{Marti2024} provide relevant techniques for this stage.

A second measurable target is predominantly monitored emission into a microwave waveguide, characterized by $\beta_{\mathrm{wg}}=\gamma/(\gamma+\gamma_{\mathrm{loss}})$. The monitored linewidth must be engineered together with the mechanical frequency to approach $\gamma/\omega_m=1$; tuning $\gamma$ by itself does not increase $g/\omega_m$. Finally, the numerical predictions use a local mechanical Lindblad bath with $\kappa_m/\omega_m=0.04$ (corresponding to a mechanical quality factor $Q_m=25$). At $g/\omega_m\sim1$, dressed-state dissipation, radiative sidebands, and the effective waveguide spectral density should be assessed using a device-specific model before quantitative extrapolation. A staged experiment can therefore progress from flux-dependent coupling spectroscopy and mechanical cooling to waveguide-branching characterization, followed by the phase-sensitive detection and conditional readout discussed in Sec.~\ref{S10C}.

\subsection{Unmonitored emission and pure dephasing}\label{S10B}

\begin{figure}[t]
\centering\includegraphics[width=\columnwidth]{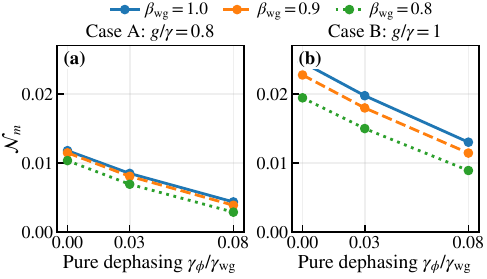}
\caption{\label{figS9}Mechanical Wigner negative volume $\Nm$ under unmonitored TLS decay and pure dephasing. (a) Case A: $g/\gamma=0.8$, $\Delta/\gamma=0.8$, $\varepsilon=0.905$; (b) case B: $g/\gamma=1$, $\Delta/\gamma=1.05$, $\varepsilon=1$. Case B uses direct output counting ($\varepsilon=1$), rather than the optimized real-displacement setting ($\varepsilon=0.96$) shown in Fig.~\ref{figS4}(b). Values are computed with $N_{\rm cutoff}=24$ and a $151\times151$ Wigner grid; selected results were independently repeated at $N_{\rm cutoff}=30$ and $34$ with a finer grid. These parameter sweeps are model-level sensitivity tests.}
\end{figure}

We extend the ideal source dynamics by adding
\begin{equation}
\mathcal L_{\rm imp}\hat{\rho}=\mathcal L\hat{\rho}+\gamma_{\rm loss}\mathcal D[\hat{\sigma}_-]\hat{\rho}+2\gamma_\phi\mathcal D[\hat{P}_e]\hat{\rho},
\end{equation}
where $\mathcal L_{\rm imp}$ is the Liouvillian including TLS imperfections, $\gamma_{\rm loss}$ denotes the unmonitored radiative decay rate, $\gamma_\phi$ is defined as the additional decay rate of the TLS coherence, and $\gamma=\gamma_{\rm wg}$ denotes the monitored radiative rate everywhere. $\mathcal D[\hat{\mathcal O}]\hat{\rho}=\hat{\mathcal O}\hat{\rho} \hat{\mathcal O}^\dagger-\{\hat{\mathcal O}^\dagger \hat{\mathcal O},\hat{\rho}\}/2$ is the Lindblad term for
operator $\hat{\mathcal O}$. This maintains the same drive Hamiltonian and detector operator $\hat{J}_\epsilon$. With $\hat{P}_e=\hat{\sigma}_+\hat{\sigma}_-$, the stationary excited-state population obeys
\begin{equation}
2\Omega\sqrt{\gamma_{\rm wg}}\,\mathrm{Re}\langle\hat{\sigma}_-\rangle_{\rm ss}=-(\gamma_{\rm wg}+\gamma_{\rm loss})\langle \hat{P}_e\rangle_{\rm ss}.
\end{equation}
Accordingly, the click-rate identity generalizes to
\begin{equation}
R_\epsilon=\epsilon^2\Omega^2+[\gamma_{\rm wg}-\epsilon(\gamma_{\rm wg}+\gamma_{\rm loss})]\langle \hat{P}_e\rangle_{\rm ss}.
\label{eq:lossrate}
\end{equation}
In particular, $R_1=\Omega^2-\gamma_{\rm loss}\langle \hat{P}_e\rangle_{\rm ss}$. The ideal flux identity $R_1=\Omega^2$ is not valid in the presence of unmonitored TLS emission. The new calculation keeps $0\le g/\gamma_{\rm wg}\le1$ and uses the original drive and mechanical bath parameters, varying the monitored branching $\beta_{\rm wg}=\gamma_{\rm wg}/(\gamma_{\rm wg}+\gamma_{\rm loss})$ and $\gamma_\phi$. The resulting dependence of the mechanical Wigner negative volume on the pure-dephasing rate for different monitored branching fractions is shown in Fig.~\ref{figS9}(a) and \ref{figS9}(b).

For the case of $\beta_{\rm wg}=0.90$ and $\gamma_\phi/\gamma_{\rm wg}=0.03$, we achieve $\Nm\simeq0.0081$ in case A and $\Nm\simeq0.0180$ in case B with the $151\times151$ integration mesh. Repeating at $N_{\rm cutoff}=24,30,34$ and $201\times201$ points yields $\Nm=0.00805037$ and $0.01794629$, stable to better than $2\times10^{-8}$ with respect to the Fock cutoff at these points. The small grid-induced changes explain why only two significant figures are appropriate for this comparison. The surviving negative volumes provide quantitative benchmarks for monitored branching and pure dephasing, complementing the coupling requirements identified in Sec.~\ref{S10A}.

\subsection{Output interference, false clicks, and readout timing}\label{S10C}

The measurement stage can be developed downstream of the TLS. Combining the propagating microwave field with a phase-stable coherent reference before photon counting changes the effective residual amplitude $\alpha$ while leaving the unconditional source dynamics unchanged. In the ideal limit this realizes $\hat J_\alpha=\alpha\hat I+\sqrt{\gamma}\hat\sigma_-$. Propagating nonclassical microwave radiation has been generated using a superconducting qubit~\cite{Lu2021}, and microwave single-photon counting has been demonstrated with distinct detector technologies~\cite{Balembois2024,Basset2026}. These results motivate an experimental sequence in which the output-interference visibility and photon-counting response are characterized independently of the mechanical heralding test.

\begin{figure}[t]
\centering\includegraphics[width=.95\columnwidth]{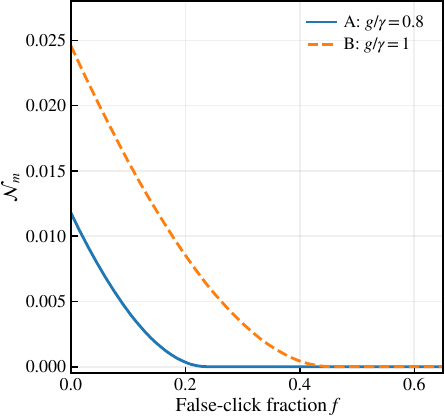}
\caption{\label{figS10}Effect of independent false triggers on the integrated mechanical Wigner negative volume $\Nm$. Case A (blue) corresponds to $(g/\gamma,\Delta/\gamma,\epsilon)=(0.8,0.8,0.905)$, whereas case B (orange) corresponds to $(g/\gamma,\Delta/\gamma,\epsilon)=(1,1.05,1)$. The false-click fraction is $f=d/(\eta_d R_\epsilon+d)$. The observed conditional mechanical state is calculated using Eq.~\eqref{eq:falseclick}, with all source parameters held fixed while $f$ is varied. Only dark-count mixing is considered in this plot.}
\end{figure}

\begin{table*}[t]
\caption{Additional model-level robustness check at $g/\gamma = 1$ and $\Delta/\gamma = 0.8$. Here, $z = \alpha/\Omega$ represents the normalized residual coherent amplitude. We compare direct counting ($z=1$) with the fixed complex-displacement setting ($z = z_\ast = 0.679 + 0.477i$), where $z_\ast$ is the optimum obtained under ideal conditions. The complex displacement is not re-optimized after introducing the imperfections.}
\begin{ruledtabular}
\begin{tabular}{lcc}
Condition & $\Nm$ (direct counting) & $\Nm$ (fixed complex displacement) \\
\hline
Ideal conditions & 0.01677 & 0.02917 \\
$\bar n_m = 1$ & 0.00498 & 0.01285 \\
$\beta_{\mathrm{wg}} = 0.9,\ \gamma_\phi/\gamma = 0.03$ & 0.01279 & 0.02298 \\
$\bar n_m = 1,\ \beta_{\mathrm{wg}} = 0.9,\ \gamma_\phi/\gamma = 0.03$ & 0.00334 & 0.00996 \\
\end{tabular}
\end{ruledtabular}
\label{tabSIII}
\end{table*}

For a downstream detector with efficiency $\eta_d$ and random selection of detected clicks from a steady-state source, a true click applies the same normalized state $\hat{\rho}_m^{(\epsilon)}$. The recorded genuine-click rate becomes $\eta_dR_\epsilon$. An independent dark-count stream of rate $d$ gives, if no additional no-click history is selected,
\begin{equation}
\begin{aligned}
\hat{\rho}_{m,\mathrm{obs}}&=\frac{\eta_dR_\epsilon\,\hat{\rho}_m^{(\epsilon)}+d\hat{\rho}_m^{\rm ss}}{\eta_dR_\epsilon+d}\\
&=(1-f)\hat{\rho}_m^{(\epsilon)}+f\hat{\rho}_m^{\rm ss},\\
f&=\frac{d}{\eta_dR_\epsilon+d}.
\end{aligned}
\label{eq:falseclick}
\end{equation}
Here, $\hat{\rho}_{m,\rm obs}$ is the state conditioned on a registered detector event, and $f$ is the false-click fraction. Figure~\ref{figS10} shows the corresponding change in negative volume for the two ideal-source baselines. In this isolated false-trigger model, the negativity remains nonzero up to $f\simeq0.24$ for case A and $f\simeq0.46$ for case B. These thresholds provide detector-quality reference points. The phase drift and mode mismatch must be characterized separately because they can change the effective displacement as well as the registered-event statistics.

The remaining bottleneck is temporal access to the conditioned mechanical state. In Fig.~\ref{figM4}(b), the negative volume decays within a few $1/\gamma$ after the click. For $\gamma/2\pi=100\,\mathrm{MHz}$, $1/\gamma\simeq1.6\,\mathrm{ns}$, so event-time resolution and readout latency become central design parameters. Phonon-parity measurements demonstrated in circuit quantum acoustodynamics~\cite{vonLupke2022} provide a mechanical readout building block. Faster conditional tomography, temporary storage or stabilization of the heralded state, and exploration of slower normalized dynamical regimes are possible future directions; each would need a corresponding source-and-readout calculation. Characterizing photon timing, reference-phase stability, and mechanical readout response in stages provides a concrete route toward testing the predicted negativity.

\subsection{Combined-imperfection robustness at fixed displacement}\label{S10D}

We next test whether the phase-sensitive advantage persists when several source imperfections act simultaneously, without readjusting the detector to each new noise setting. At $(g/\gamma,\Delta/\gamma)=(1,0.8)$, we compare direct counting ($z=1$) with the complex setting $z=z_\ast=0.679+0.477i$ selected under ideal conditions, where $z=\alpha/\Omega$.

Table~\ref{tabSIII} summarizes the resulting negative volumes. With $\bar n_m=1$, the fixed complex displacement gives $\Nm\simeq0.01285$, versus $0.00498$ for direct counting. For $\beta_{\mathrm{wg}}=0.9$ and $\gamma_\phi/\gamma=0.03$, the corresponding values are $0.02298$ and $0.01279$. When thermal occupation, unmonitored emission, and pure dephasing are all included, the complex setting still yields $\Nm\simeq0.00996$, compared with $0.00334$ for direct counting. It is indicated that, under the combined imperfections, the fixed complex-displacement setting retains a negative volume approximately three times that of direct counting, without re-optimizing the detector displacement. This advantage at an unchanged detector setting supplies a useful target for future integrated experiments: source coupling and cooling establish the state-preparation conditions, while phase-stable output interference improves the heralded negative volume.